\documentclass[10pt,twocolumn,amsmath,amssymb,aps,pra,showpacs,longbibliography,superscriptaddress]{revtex4-1}
\usepackage[latin9]{inputenc}
\usepackage{amsmath}
\usepackage{amssymb}
\usepackage{graphicx}
\usepackage{esint}

\makeatletter

\usepackage{amsfonts}
\usepackage{graphics}

\makeatother

\begin{document}
\title{Long-lived spin demons in layered altermagnetic metals}
\author{Hui Hu}
\email{Corresponding author: hhu@swin.edu.au}

\affiliation{Centre for Quantum Technology Theory, Swinburne University of Technology,
Melbourne 3122, Australia}
\author{Xia-Ji Liu}
\affiliation{Centre for Quantum Technology Theory, Swinburne University of Technology,
Melbourne 3122, Australia}
\date{\today}
\begin{abstract}
We predict long-lived spin collective excitations, namely spin demons,
in a layered altermagnetic metal with Coulomb interactions, within
the random-phase approximation. Demons are acoustic plasmon modes
arising from out-of-phase oscillations of electrons in different energy
bands. Although such modes have previously been proposed in systems
subject to either an external magnetic field or altermagnetic order,
their quality factors are typically limited to around 10. Here, we
demonstrate that the combined effects of magnetic field and altermagnetism
can substantially enhance the quality factor, reaching values of several
tens along specific momentum directions. A similar enhancement is
found in structurally engineered layered altermagnets with suppressed
interlayer tunneling, where out-of-phase charge-density oscillations
occur between adjacent layers. These long-lived modes produce pronounced
and narrow peaks in the electron energy-loss function at the demon
energy, providing a distinctive spectroscopic signature of spin demons.
We further investigate their temperature dependence and find that
these excitations can remain well defined at temperatures of a few
percent of the Fermi temperature. Our results suggest that long-lived
spin demons may be observable in quasi-two-dimensional altermagnetic
metals, such as KV$_{2}$Se$_{2}$O and RbV$_{2}$Te$_{2}$O. 
\end{abstract}
\maketitle

\section{Introduction}

Collective excitations are central to the many-body physics of interacting
electron systems. In a single-band electron gas in three dimensions,
the long-range Coulomb interaction pushes the charge-density oscillation
to a finite plasma frequency, producing the familiar plasmon \citep{Bohm1953}.
In multi-component systems, where electrons occupy several bands or
spin species, the collective response becomes richer. Out-of-phase
oscillations of different carrier components can screen each other's
charge and largely cancel the long-range Coulomb energy cost. This
produces an acoustic mode with a linear dispersion at long wavelengths,
first discussed by Pines and termed as a demon \citep{Pines1956}.
Since then, demons have attracted considerable interest in connection
with low-energy phenomena in multiband metals such as electron-phonon
coupling \citep{Sinha1983} and unconventional pairing \citep{Ihm1981,Choi2024}.
Despite their importance, a main drawback exists: demons are usually
strongly damped, as they lie inside the particle-hole continuum of
the slower carrier component \citep{Ruvalds1981}. Recent electron
energy-loss spectroscopy (EELS) measurements have identified a Pines'
demon in a bulk three-dimensional metal \citep{Husain2023}, showing
that such modes can exist and be detected in real materials. Nevertheless,
short-lived modes are difficult to fully resolve and exploit in practical
applications. Identifying suitable electronic systems and physical
mechanisms that support long-lived demon modes therefore remains an
interesting and important challenge.

The spin degree of freedom of electrons offers a natural route. In
a spin-polarized electron gas, the two spin species act as distinct
carrier components with different Fermi velocities. Agarwal et al.
showed that an external magnetic field can then support a spin demon,
formed by out-of-phase oscillations of spin-up and spin-down densities
\citep{Agarwal2014}. The recent discovery of altermagnets suggests
a field-free alternative. Altermagnets are collinear magnets with
compensated magnetization but momentum-dependent spin splitting of
the bands, enforced by crystal symmetry rather than by relativistic
spin-orbit coupling \citep{Hayami2019,Smejkal2020,Smejkal2022,Liu2026ROPP}.
This combination of vanishing net magnetization and large spin splitting
makes them an attractive platform for spin-resolved collective physics.
Gunnink et al. recently predicted that altermagnetic order can itself
host spin demons, with a quality factor of about 10 \citep{Gunnink2025}.
To probe the mode, they proposed spin-polarized EELS, which measures
the spin-density dynamic structure factor (DSF). This is a promising
starting point \citep{Rostami2025,Sun2026,Sarwar2026}, but a larger
quality factor, together with a probe that couples unambiguously to
the demon, would substantially improve the prospects for detection
and application.

The two mechanisms have so far been studied separately, which raises
a natural question: can the demon lifetime be increased by combining
them, or by engineering the structure of electronic systems? The answer
is far from obvious. A magnetic field and altermagnetic order modify
the spin-resolved Fermi surfaces in fundamentally different ways,
while Landau damping is governed by the overlap between the collective-mode
dispersion and the particle-hole continuum. In particular, the anisotropic
spin splitting induced by altermagnetic order suggests that the damping
may depend sensitively on the propagation direction, potentially giving
rise to regimes of exceptionally weak damping along selected directions.
Layered structures offer an additional route to controlling collective
excitations, as demonstrated in studies of collective modes in superconductors
\citep{Fertig1990,Fertig1991,Cote1993,Ohashi1998}. In the limit of
suppressed interlayer tunneling, different layers behave as distinct
carrier components, whose out-of-phase oscillations may support acoustic-like
collective modes with potentially enhanced lifetimes. This layered
setting is also experimentally relevant. The recently discovered altermagnetic
metals KV$_{2}$Se$_{2}$O and RbV$_{2}$Te$_{2}$O exhibit quasi-two-dimensional
crystal structures \citep{Jiang2025,Zhang2025}. Their layered geometry
and relatively weak interlayer coupling make them promising material
platforms for realizing the layered model of interest. Furthermore,
the anisotropic in-plane altermagnetic spin splitting provides a natural
mechanism for achieving direction-dependent Landau damping and potentially
long-lived demon modes.

In this work, we use the random-phase approximation (RPA) to study
spin demons in a layered altermagnetic metal with Coulomb interactions.
We first reproduce the results of the previous works in Refs. \citep{Agarwal2014}
and \citep{Gunnink2025} as benchmarks. We then show that the combined
action of an external magnetic field and altermagnetism along specific
momentum directions greatly improve the demon quality factor from
about 10 to a few tens. We further show that a structurally engineered
layered altermagnet with suppressed interlayer tunneling, in which
electrons in adjacent layers oscillate out of phase, gives a comparable
enhancement. To connect with experiment, we calculate the EELS loss
function and find a very sharp peak at the demon energy, which provides
a direct spectroscopic signature of the long-lived mode. In the Appendix,
we contrast the loss function with the spin-density DSF considered
previously, and show that the loss function is the more suitable probe
of the spin demon. Finally, we examine finite-temperature effects
and find that the long-lived demon survives at temperatures of a few
percent of the Fermi temperature, so it could be accessible in realistic
materials such as KV$_{2}$Se$_{2}$O and RbV$_{2}$Te$_{2}$O \citep{Jiang2025,Zhang2025}.

The paper is organized as follows. Section II introduces the model
Hamiltonian and the RPA formalism. Section III investigates the dispersion
and quality factor of spin demons in the presence of magnetic fields
and altermagnetic order. Section IV extends the analysis to layered
altermagnetic systems, while Sec. V explores finite-temperature effects.
Finally, Sec. VI summarizes our main findings and presents the conclusions.
The Appendix provides a comparative analysis of the EELS loss function
and the spin-density DSF.

\section{Theoretical framework}

\subsection{Model Hamiltonian}

We consider a quasi-two-dimensional altermagnetic metal with Coulomb
interactions, described by the model Hamiltonian, $\mathcal{H}=\mathcal{H}_{0}+\mathcal{H}_{\mathrm{int}},$
where the single-particle part is given by 
\begin{equation}
\mathcal{H}_{0}=\sum_{\boldsymbol{k}\sigma}\xi_{\boldsymbol{k}\sigma}c_{\boldsymbol{k}\sigma}^{\dagger}c_{\boldsymbol{k}\sigma},
\end{equation}
with 
\begin{equation}
\xi_{\boldsymbol{k}\sigma}=\frac{\hbar^{2}}{2m}\left(k^{2}+\sigma\lambda k_{x}k_{y}\right)-\mu-\sigma h.
\end{equation}
Here, $c_{\boldsymbol{k}\sigma}^{\dagger}$ ($c_{\boldsymbol{k}\sigma}$)
creates (annihilates) an electron with momentum $\boldsymbol{k}$
and spin $\sigma=\pm1$, $m$ is the effective electron mass, $\mu$
is the chemical potential, and $h\geq0$ denotes the external Zeeman
field. The dimensionless parameter $\lambda\geq0$ characterizes the
strength of the $d_{xy}$-wave altermagnetic order \citep{Hu2025PRB,Hu2025AB,Liu2026PRB},
with $\lambda<2$ ensuring a positive-definite band dispersion.

The momentum-dependent spin splitting, proportional to $k_{x}k_{y}$,
changes sign under a $\pi/2$ rotation, while remaining invariant
under spatial inversion. Accordingly, in the absence of an external
magnetic field, the Hamiltonian preserves a combined symmetry $C_{4z}\mathcal{T}$
involving a $\pi/2$ spatial rotation and a spin flip, which exchanges
the two spin bands. A finite magnetic field breaks this combined symmetry
through the additional Zeeman splitting. The interplay between the
altermagnetic order and the magnetic field therefore leads to an anisotropic
spin splitting of the electronic bands. We note that the present model
adopts a different coordinate convention from that used in Ref. \citep{Gunnink2025},
where the altermagnetic spin splitting is proportional to $k_{x}^{2}-k_{y}^{2}$.
The two Hamiltonians are, however, equivalent up to a rotation of
the momentum coordinates by $\pi/4$, which transforms the $d_{xy}$-wave
form factor $k_{x}k_{y}$ into the $d_{x^{2}-y^{2}}$-wave form factor
$k_{x}'^{2}-k_{y}'^{2}$. Thus, they describe the same underlying
$d$-wave altermagnetic band structure, with the principal axes of
the spin-resolved Fermi surfaces rotated by $\pi/4$.

In addition to the single-particle Hamiltonian, we consider the long-range
Coulomb interaction between electrons. The interaction Hamiltonian
is given by \citep{Giuliani2005} 
\begin{equation}
\mathcal{H}_{\mathrm{int}}=\frac{1}{2A}\sum_{\boldsymbol{q}}V_{c}(\boldsymbol{q})\rho_{\boldsymbol{q}}\rho_{-\boldsymbol{q}},\label{eq:H_int}
\end{equation}
where $A$ is the in-plane area, $V_{c}(\boldsymbol{q})$ denotes
the Fourier-transformed Coulomb interaction, and $\rho_{\boldsymbol{q}}=\sum_{\boldsymbol{k}\sigma}c_{\boldsymbol{k}+\boldsymbol{q},\sigma}^{\dagger}c_{\boldsymbol{k}\sigma}$
is the Fourier component of the electron-density operator. The uniform
background contribution at $\boldsymbol{q}=0$ is understood to be
subtracted to ensure charge neutrality. In this work, we consider
two types of Coulomb interactions, corresponding to an isolated two-dimensional
electron system and a layered material, respectively.

For an isolated two-dimensional electron system embedded in a dielectric
environment with relative permittivity $\epsilon_{r}$, the Coulomb
potential in momentum space is 
\begin{equation}
V_{c}^{\mathrm{2D}}(\boldsymbol{q})=\frac{e^{2}}{2\epsilon_{0}\epsilon_{r}q},\label{eq:V_2D}
\end{equation}
where $\epsilon_{0}$ is the vacuum permittivity and $q=\left|\boldsymbol{q}\right|$
is the in-plane momentum magnitude. For layered materials, we consider
an infinite stack of two-dimensional conducting layers separated by
an interlayer distance $d$. The Coulomb interaction can then be expressed
as \citep{Fertig1990,Cote1993} 
\begin{equation}
V_{c}^{\mathrm{layer}}(q,q_{z})=\frac{e^{2}}{2\epsilon_{0}\epsilon_{r}q}f(q,q_{z}),\label{eq:V_layer}
\end{equation}
where $q_{z}$ is the out-of-plane momentum, and 
\begin{equation}
f(q,q_{z})=\frac{\sinh(qd)}{\cosh(qd)-\cos(q_{z}d)}\label{eq:form_factor}
\end{equation}
is a dimensionless form factor describing the effect of interlayer
Coulomb coupling. In the limit of large interlayer separation, $qd\gg1$,
the form factor approaches $f(q,q_{z})\simeq1,$ and consequently
$V_{c}^{\mathrm{layer}}(q,q_{z})\longrightarrow V_{c}^{\mathrm{2D}}(q).$
This limit corresponds to electronically decoupled two-dimensional
layers, for which the interlayer Coulomb coupling becomes negligible
at finite in-plane momentum. In the opposite limit of closely spaced
layers, $qd\ll1$ and $q_{z}d\ll1$, expanding the hyperbolic and
trigonometric functions yields $f(q,q_{z})\simeq2q/[d(q^{2}+q_{z}^{2})].$
The corresponding Coulomb interaction becomes $V_{c}^{\mathrm{layer}}(q,q_{z})\simeq e^{2}/[\epsilon_{0}\epsilon_{r}d(q^{2}+q_{z}^{2})].$
This recovers the three-dimensional Coulomb interaction in the continuum
limit, with the factor $1/d$ arising from the conversion of the discrete
layer sum into a continuous out-of-plane momentum integral. These
two limiting cases provide a unified description of Coulomb interactions
ranging from isolated two-dimensional electron systems to quasi-three-dimensional
layered materials.

In the following, we treat the Coulomb interaction within the random-phase
approximation (RPA) \citep{Bohm1953,Giuliani2005}, which sums the
series of density-polarization bubble diagrams and provides a framework
for investigating the collective charge excitations arising from the
coupled dynamics of the two spin-split bands.

\subsection{RPA response functions}

Let us start from the bare charge-density and spin-density susceptibilities
calculated from the single-particle Green's functions \citep{Giuliani2005},
\begin{equation}
\chi_{ab}^{0}(\boldsymbol{q},\omega)=\frac{1}{A}\sum_{\boldsymbol{k}\sigma}\gamma_{a\sigma}\gamma_{b\sigma}\frac{n_{F}(\xi_{\boldsymbol{k}\sigma})-n_{F}(\xi_{\boldsymbol{k}+\boldsymbol{q},\sigma})}{\omega+\xi_{\boldsymbol{k}\sigma}-\xi_{\boldsymbol{k}+\boldsymbol{q},\sigma}+i0^{+}},\label{eq:bare_susceptibility}
\end{equation}
where the indices $a,b=c,s$ label to the charge- and spin-density
channels, respectively. The corresponding vertices are $\gamma_{c\sigma}=1$
and $\gamma_{s\sigma}=\sigma$, while $n_{F}(\xi)=[e^{\beta\xi}+1]^{-1}$
denotes the Fermi-Dirac distribution, with $\beta=1/(k_{B}T)$. Within
RPA, the Coulomb interaction couples directly to the charge channel,
leading to the interacting charge-density response \citep{Agarwal2014,Giuliani2005}
\begin{equation}
\chi_{cc}^{\mathrm{RPA}}(\mathbf{\boldsymbol{q}},\omega)=\frac{\chi_{cc}^{0}(\boldsymbol{q},\omega)}{1-V_{c}(\boldsymbol{q})\chi_{cc}^{0}(\boldsymbol{q},\omega)}.\label{eq:RPA_density}
\end{equation}
The corresponding spin-density response, including the coupling between
charge and spin fluctuations, is \citep{Agarwal2014,Giuliani2005}
\begin{equation}
\chi_{ss}^{\mathrm{RPA}}(\boldsymbol{q},\omega)=\chi_{ss}^{0}(\boldsymbol{q},\omega)+\frac{V_{c}(\boldsymbol{q})\chi_{sc}^{0}(\boldsymbol{q},\omega)\chi_{cs}^{0}(\boldsymbol{q},\omega)}{1-V_{c}(\boldsymbol{q})\chi_{cc}^{0}(\boldsymbol{q},\omega)}.\label{eq:RPA_spin}
\end{equation}
Here, $V_{c}(\boldsymbol{q})$ represents either the pure two-dimensional
or layered Coulomb interaction introduced above. The collective charge
excitations are determined by the zeros of the dielectric function
\citep{Agarwal2014,Giuliani2005}, 
\begin{equation}
\varepsilon(\boldsymbol{q},\omega)=1-V_{c}(\boldsymbol{q})\chi_{cc}^{0}(\boldsymbol{q},\omega).\label{eq:dielectric_function}
\end{equation}

An experimentally relevant quantity for probing collective charge
excitations is the electron energy-loss spectroscopy (EELS) loss function
\citep{Abbamonte2025}, 
\begin{equation}
\mathcal{L}(\boldsymbol{q},\omega)=-\mathrm{Im}\left[\frac{1}{\varepsilon(\boldsymbol{q},\omega)}\right].\label{eq:EELS_loss}
\end{equation}
Its spectral peaks reveal collective charge excitations, including
conventional plasmons and acoustic demon modes.

The dynamic structure factor (DSF) provides complementary information
about the spectral weight of charge and spin fluctuations. Using the
fluctuation-dissipation theorem, the charge-density and spin-density
DSFs are given by 
\begin{equation}
S_{cc}(\boldsymbol{q},\omega)=-\frac{1}{\pi}\frac{\mathrm{Im}\,\chi_{cc}^{\mathrm{RPA}}(\boldsymbol{q},\omega)}{1-e^{-\beta\omega}},\label{eq:Scc}
\end{equation}
and 
\begin{equation}
S_{ss}(\boldsymbol{q},\omega)=-\frac{1}{\pi}\frac{\mathrm{Im}\,\chi_{ss}^{\mathrm{RPA}}(\boldsymbol{q},\omega)}{1-e^{-\beta\omega}}.\label{eq:Sss}
\end{equation}
The charge-density DSF characterizes the spectral distribution of
charge fluctuations, while the spin-density DSF describes longitudinal
spin fluctuations. Their comparison allows us to identify the charge
and spin characters of the collective excitations and to investigate
how the altermagnetic spin-splitting and Coulomb interactions modify
their spectral properties.

\subsection{Zero-temperature bare response functions}

At zero temperature, the bare response function for each spin species
is given by \citep{Giuliani2005} 
\begin{equation}
\chi_{\sigma}^{0}(\boldsymbol{q},\omega)=\int\frac{d^{2}\boldsymbol{k}}{(2\pi)^{2}}\frac{\Theta(-\xi_{\boldsymbol{k}\sigma})-\Theta(-\xi_{\boldsymbol{k+q},\sigma})}{\omega+\xi_{\boldsymbol{k}\sigma}-\xi_{\boldsymbol{k+q},\sigma}+i0^{+}},\label{eq: chi_s0}
\end{equation}
where the summation $(1/A)\sum_{\boldsymbol{k}}$ has been converted
to an integral $\int d^{2}\boldsymbol{k}/(2\pi)^{2}$, $\Theta(x)$
is the Heaviside step function, and the spin-splitting dispersion
is $\xi_{\boldsymbol{k}\sigma}=\hbar^{2}(k_{x}^{2}+k_{y}^{2}+\sigma\lambda k_{x}k_{y})/(2m)-\mu_{\sigma}$
with $\mu_{\sigma}\equiv\mu+\sigma h$. Although the dispersion is
anisotropic, its quadratic form can be made isotropic by a linear
transformation of momentum \citep{Gunnink2025}. To this end, we introduce
the two by two matrix 
\begin{equation}
\mathsf{A}_{\sigma}=\begin{pmatrix}1 & \sigma\lambda/2\\
\sigma\lambda/2 & 1
\end{pmatrix},
\end{equation}
and take the transformation $\tilde{\boldsymbol{k}}=\mathsf{A}_{\sigma}^{1/2}\boldsymbol{k}$.
The kinetic energy then becomes $\xi_{\boldsymbol{k}\sigma}=\hbar^{2}\tilde{\boldsymbol{k}}^{2}/(2m)-\mu_{\sigma}$.
Under this transformation, the integration measure acquires a Jacobian
factor, $d^{2}\boldsymbol{k}=d^{2}\tilde{\boldsymbol{k}}/D$, where
$D=\sqrt{\det\mathsf{A}_{\sigma}}=\sqrt{1-\lambda^{2}/4}$. The transformed
momentum transfer is $\tilde{\boldsymbol{q}}=\mathsf{A}_{\sigma}^{1/2}\boldsymbol{q}$,
whose magnitude is 
\begin{equation}
q_{\sigma}\equiv\left|\tilde{\boldsymbol{q}}\right|=q\sqrt{1+\frac{\sigma\lambda}{2}\sin(2\varphi_{q})}.
\end{equation}
Thus, the original anisotropic response is reduced to the \emph{isotropic}
two-dimensional Lindhard function (see below), evaluated at the rescaled
momentum transfer $q_{\sigma}$ and with an overall factor $1/D$.

In the transformed coordinates, the occupied states form a circular
Fermi sea with Fermi wave-vector $k_{F,\sigma}=\sqrt{2m\mu_{\sigma}}/\hbar$
and Fermi velocity $v_{F,\sigma}=\hbar k_{F,\sigma}/m$. The radial
integration is therefore restricted to $k<k_{F,\sigma}$. By shifting
the momentum in the second term of the numerator of Eq. (\ref{eq: chi_s0}),
the bare response function can be expressed as the difference of two
integrals over this Fermi disk. Performing the angular integration
then gives the standard analytical result for a two-dimensional parabolic
energy band. Specifically, introducing the density of states per spin
species, $N_{0}=m/(2\pi\hbar^{2}D)$, together with the dimensionless
momentum $x_{\sigma}=q_{\sigma}/(2k_{F,\sigma})$, and dimensionless
frequency $z_{\sigma}=(\omega+i0^{+})/(\hbar v_{F,\sigma}q_{\sigma})$,
the spin-resolved bare response function can be expressed in the compact
form \citep{Gunnink2025,Giuliani2005} 
\begin{equation}
\chi_{\sigma}^{0}(\boldsymbol{q},\omega)=-N_{0}\left[1-\frac{F(z_{\sigma}+x_{\sigma})-F(z_{\sigma}-x_{\sigma})}{2x_{\sigma}}\right],\label{eq:Lindhard2D}
\end{equation}
where $F(z)=\sqrt{z-1}\sqrt{z+1}$. The square roots are defined according
to the retarded analytic continuation, with $F(z)\sim z$ for large
$|z|$ in the upper half of the complex-frequency plane. This prescription
ensures the correct analytic structure of the response function.

Due to the imaginary part of $F(z),$ a particle-hole continuum arises
between by the upper and lower edges 
\begin{equation}
\omega_{\pm,\sigma}(q_{\sigma})=\hbar v_{F,\sigma}q_{\sigma}\pm\frac{\hbar^{2}q_{\sigma}^{2}}{2m}.
\end{equation}
For positive frequencies and $q_{\sigma}<2k_{F,\sigma}$, it occupies
the interval $\max[0,\omega_{-,\sigma}]\leq\omega\leq\omega_{+,\sigma}$,
with the lower edge vanishing at $q_{\sigma}=2k_{F,\sigma}$. Inside
this continuum, the response function acquires a finite imaginary
part due to particle-hole excitations, whereas it is purely real outside
the continuum. These boundaries will be important in identifying the
undamped and Landau-damped collective modes discussed below.

The charge and spin response functions are obtained by combining the
two spin-resolved contributions according to their respective vertices.
We thus obtain 
\begin{eqnarray}
\chi_{cc}^{0} & = & \chi_{ss}^{0}=\chi_{\sigma=+1}^{0}(\boldsymbol{q},\omega)+\chi_{\sigma=-1}^{0}(\boldsymbol{q},\omega),\\
\chi_{cs}^{0} & = & \chi_{sc}^{0}=\chi_{\sigma=+1}^{0}(\boldsymbol{q},\omega)-\chi_{\sigma=-1}^{0}(\boldsymbol{q},\omega).
\end{eqnarray}
The mixed charge-spin responses $\chi_{cs}^{0}$ and $\chi_{sc}^{0}$
are generally nonzero when the two spin branches have different Fermi
momenta or direction-dependent effective momentum transfers.

\subsection{Plasmon modes}

Before turning to spin-demon excitations, we first briefly discuss
the plasmon modes, which correspond to the zeros of the RPA dielectric
function \citep{Giuliani2005}, $\varepsilon(\boldsymbol{q},\omega)=1-V_{c}(\boldsymbol{q})\chi_{cc}^{0}(\boldsymbol{q},\omega)=0$,
and appear as undamped collective excitations outside the particle-hole
continuum.

We first consider an isolated two-dimensional electron gas. At zero
temperature, the density in each spin species is $n_{\sigma}=N_{0}\mu_{\sigma}=N_{0}(\mu+\sigma h)$,
provided both species are occupied. The total density $n=n_{+}+n_{-}$
and spin polarization $P=(n_{+}-n_{-})/n$ are therefore related to
the chemical potential and Zeeman field through $n=2N_{0}\mu$ and
$P=h/\mu$. Equivalently, $\mu=n/(2N_{0})$ and $h=P\mu$. We also
introduce the conventional dimensionless interaction parameter $r_{s}=(a_{B}^{*}\sqrt{\pi n})^{-1}$,
where $a_{B}^{*}=4\pi\epsilon_{0}\epsilon_{r}\hbar^{2}/(me^{2})$
is the effective Bohr radius. In the absence of altermagnetism and
spin polarization ($\lambda=h=0$), the long-wavelength plasmon has
the standard two-dimensional dispersion, 
\begin{equation}
\omega_{\mathrm{pl},0}(q)=\sqrt{\frac{ne^{2}}{2m\epsilon_{0}\epsilon_{r}}q}.
\end{equation}
In the presence of altermagnetism and Zeeman field, the high-frequency
expansion of the bare charge response gives rise to, 
\begin{equation}
\omega_{\mathrm{pl}}^{2}(\boldsymbol{q})=\frac{e^{2}N_{0}}{2\epsilon_{0}\epsilon_{r}m}\left[2\mu+\lambda h\sin(2\varphi_{q})\right]q.
\end{equation}
Using the relations between $n$, $P$, $\mu$, and $h$, the dispersion
can be expressed in dimensionless form as 
\begin{equation}
\frac{\omega_{\mathrm{pl}}(\boldsymbol{q})}{\omega_{\mathrm{pl},0}(q)}=\sqrt{1+\frac{\lambda P}{2}\sin(2\varphi_{q})}.\label{eq: Plasmon2D}
\end{equation}
Thus, the leading-order plasmon dispersion becomes anisotropic only
when both the altermagnetic coupling and spin polarization are finite.
The anisotropy exhibits the characteristic $d_{xy}$-wave angular
dependence and vanishes when either $\lambda=0$ or $P=0$.

We next consider a layered electron system with interlayer spacing
$d$, for which the Coulomb interaction depends on both the in-plane
momentum $q$ and the out-of-plane momentum $q_{z}$. For in-phase
oscillations of different layers ($q_{z}=0$), the effective interaction
diverges as $1/q^{2}$ in the long-wavelength limit. Consequently,
the plasmon becomes an optical mode with a finite frequency as $q\to0$:
\begin{equation}
\omega_{\mathrm{pl}}(\boldsymbol{q},0)=\sqrt{\frac{e^{2}n}{\epsilon_{0}\epsilon_{r}md}}\sqrt{1+\frac{\lambda P}{2}\sin(2\varphi_{q})}.
\end{equation}
This optical mode frequency is directly controlled by the total density
and spin polarization. As in the isolated-layer case, its leading
angular dependence requires both finite altermagnetic coupling and
finite spin polarization.

A different behavior occurs for out-of-phase oscillations, in particular
at $q_{z}d=\pi$. In this case, the layered Coulomb interaction is
$V_{c}(q,\pi/d)=[e^{2}/(2\epsilon_{0}\epsilon_{r}q)]\tanh(qd/2)$,
and its small-$q$ expansion is 
\begin{equation}
V_{c}(q,\pi/d)=\frac{e^{2}d}{4\epsilon_{0}\epsilon_{r}}\left[1-\frac{(qd)^{2}}{12}+O(q^{4}d^{4})\right].
\end{equation}
As the interaction approaches a finite constant as $q\to0$, the plasmon
mode is acoustic with a dispersion $\omega_{\mathrm{pl}}(\boldsymbol{q},\pi/d)=c_{\mathrm{pl}}q+O(q^{2})$.
In the strict long-wavelength limit, its velocity $c_{\mathrm{pl}}$
is determined by 
\begin{equation}
1-\frac{e^{2}d}{4\epsilon_{0}\epsilon_{r}}N_{0}\sum_{\sigma=\pm1}\left[\frac{u_{\sigma}}{\sqrt{u_{\sigma}^{2}-1}}-1\right]=0,
\end{equation}
where $u_{\sigma}\equiv c_{\mathrm{pl}}/[v_{F,\sigma}\sqrt{1+\sigma\lambda\sin(2\varphi_{q})/2}]$.
This implicit equation retains the full dependence on the ratio of
the mode velocity to the Fermi velocities and is appropriate when
the acoustic-mode velocity is not much larger than the characteristic
Fermi velocities. An undamped acoustic mode requires its phase velocity
to lie outside both particle-hole continua; otherwise, Landau damping
leads to a complex mode frequency.

In the additional high-velocity limit, $c_{\mathrm{pl}}\gg v_{F,\sigma}$,
the bare response function may be expanded in powers of the small
parameter $v_{F,\sigma}/c_{\mathrm{pl}}$. The leading acoustic dispersion
then takes the simple form 
\begin{equation}
\omega_{\mathrm{pl}}^{2}(\boldsymbol{q},\pi/d)\simeq\frac{e^{2}dn}{4\epsilon_{0}\epsilon_{r}m}\left[1+\frac{\lambda P}{2}\sin(2\varphi_{q})\right]q^{2},
\end{equation}
leading to 
\begin{equation}
c_{\mathrm{pl}}\simeq\sqrt{\frac{e^{2}dn}{4\epsilon_{0}\epsilon_{r}m}}\sqrt{1+\frac{\lambda P}{2}\sin(2\varphi_{q})}.
\end{equation}
Remarkably, the plasmon dispersions in all cases exhibit the same
angular dependence on the momentum direction, entering through the
common factor $\sqrt{1+\lambda P\sin(2\varphi_{q})/2}$.

\section{Spin demons of an isolated two-dimensional electron gas }

We now turn to spin-demon excitations in an isolated two-dimensional
electron gas, which are collective modes predominantly characterized
by spin-density fluctuations. Unlike conventional plasmons, spin demons
can emerge in the frequency window between the particle-hole continua
of the two spin species, where one species supports an undamped response
while the other provides a dissipative contribution. The long-range
Coulomb interaction suppresses charge-density fluctuations, thereby
favouring a predominantly spin-like collective excitation. Consequently,
the existence and damping of spin demons are closely tied to the separation
of the spin-resolved particle-hole continua.

\subsection{Zeeman-field induced spin demons}

\begin{figure}
\begin{centering}
\includegraphics[width=0.5\textwidth]{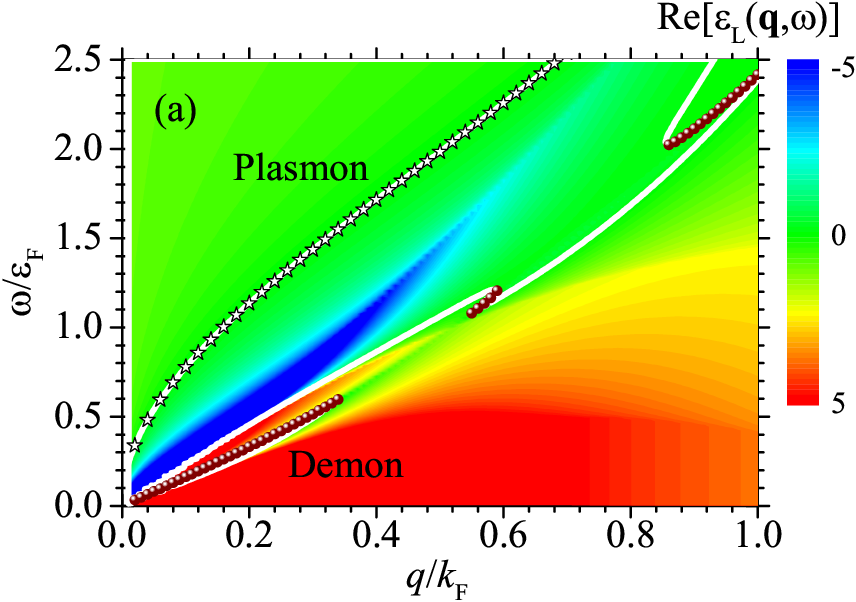} 
\par\end{centering}
\begin{centering}
\includegraphics[width=0.5\textwidth]{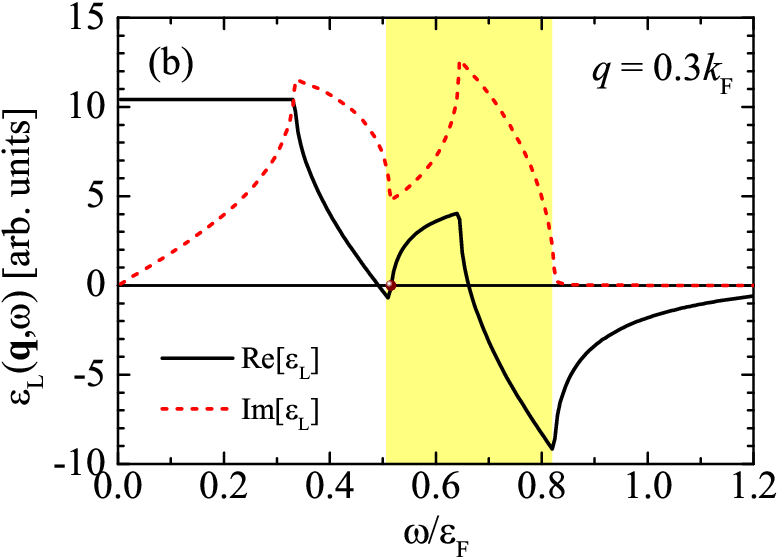} 
\par\end{centering}
\caption{\label{fig1: hReEPSL} (a) Contour plot of the real part of the dielectric
function, $\textrm{Re}\varepsilon_{L}(\boldsymbol{q},\omega)$, in
arbitrary units in the $q$-$\omega$ plane at spin polarization $P=0.5$.
The white curves mark the zeros of $\textrm{Re}\varepsilon_{L}(\boldsymbol{q},\omega)$.
The demon state (i.e., the second zero) and the plasmon mode are denoted
by solid circles and open stars, respectively. (b) Frequency dependence
of the real and imaginary parts of the dielectric function at $q=0.3k_{F}$,
represented by solid and dashed lines, respectively. The shaded region
highlights the pseudogap window, $\omega_{+\downarrow}<\omega<\omega_{+\uparrow}$,
bounded by the upper edges of the electron-hole continua of the minority-
and majority- spin components, $\omega_{+\downarrow}$ and $\omega_{+\uparrow}$,
respectively. The second zero (i.e., solid circle just above the lower
edge $\omega_{+\downarrow}$ of $\textrm{Re}\varepsilon_{L}(\boldsymbol{q},\omega)$)
at the energy $\omega_{d}$ corresponds to the spin demon. }
\end{figure}

\begin{figure*}
\begin{centering}
\includegraphics[width=0.4\textwidth]{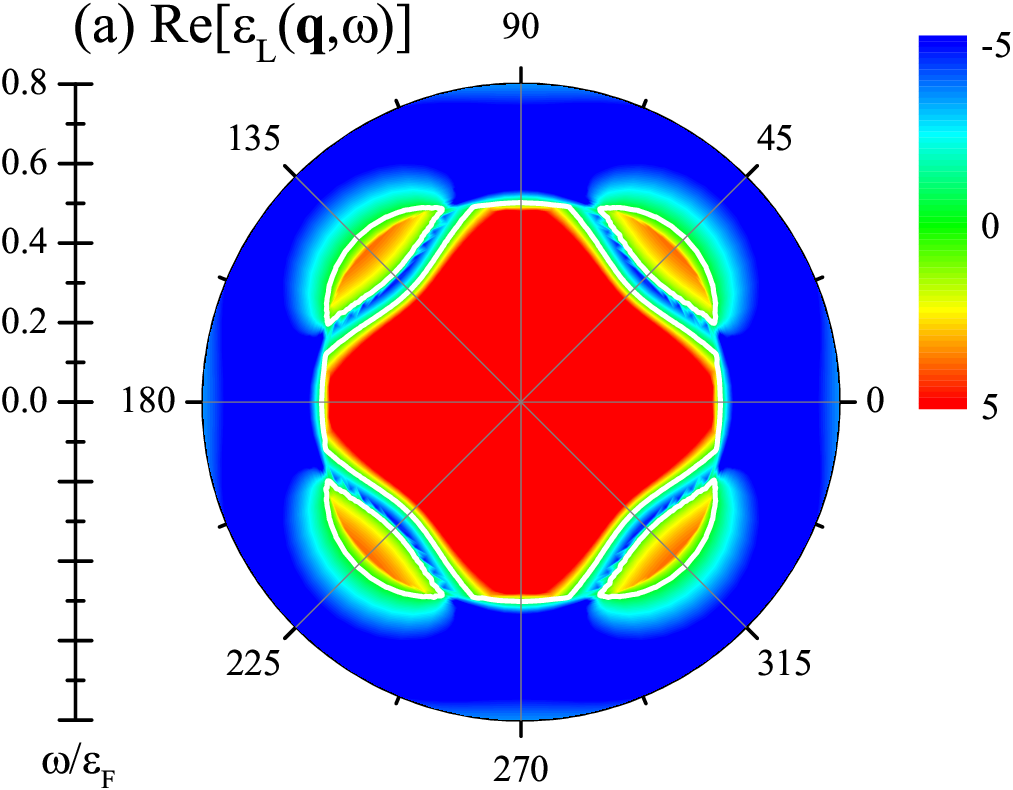}\includegraphics[width=0.6\textwidth]{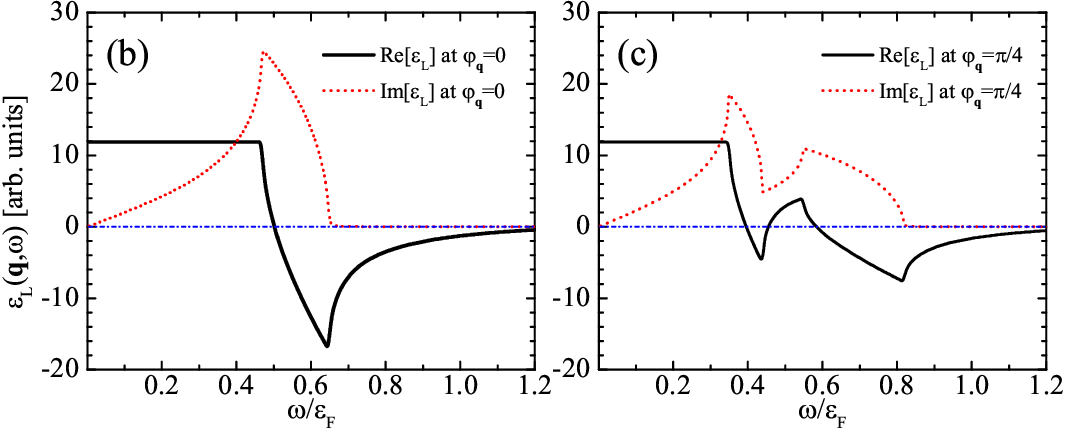} 
\par\end{centering}
\caption{\label{fig2: amReEPSL} (a) Polar contour plot of the real part of
the dielectric function, $\textrm{Re}\varepsilon_{L}(\boldsymbol{q},\omega)$,
in arbitrary units in the $\omega$-$\varphi_{\boldsymbol{q}}$ plane
for an altermagnetic coupling of $\lambda=1$ and a fixed momentum
$q=0.3k_{F}$. The white curves indicate the zeros of $\textrm{Re}\varepsilon_{L}(\boldsymbol{q},\omega)$.
(b,c) Frequency dependence of the real (solid lines) and imaginary
(dashed lines) parts of the dielectric function at $q=0.3k_{F}$ for
two momentum directions: $\varphi_{\boldsymbol{q}}=0$ in (b) and
$\varphi_{\boldsymbol{q}}=\pi/4$ in (c).}
\end{figure*}

As a simple illustration, we first consider the Zeeman-field-induced
spin-demon state and reproduce the results of Agarwal et al. {[}Fig.
2(a){]}, using the same parameters, namely $r_{s}=2$ and $P=0.5$,
but at a larger momentum $q=0.3k_{F}$. The resulting collective-mode
dispersion exhibits an acoustic spin-demon branch within the pseudogap
region, $\omega_{+,\downarrow}(q)<\omega<\omega_{+,\uparrow}(q)$,
as shown by the second zero in Fig. \ref{fig1: hReEPSL}(b) at the
energy $\omega_{d}$. Following Agarwal et al. \citep{Agarwal2014},
this pseudogap denotes a frequency window in which particle-hole excitations
are forbidden for the minority-spin species but remain allowed for
the majority-spin species. The spin-demon mode appears as a collective
pole at $\omega=\omega_{d}-i\Gamma$ in this region, with a relatively
weak Landau damping (i.e., $\Gamma$) reflecting the restricted phase
space for particle-hole excitations. Its acoustic character originates
from the predominantly out-of-phase oscillations of the two spin populations,
which suppress the net charge-density fluctuations and consequently
weaken the restoring force associated with the long-range Coulomb
interaction.

We have also extended the calculations over a wider range of momenta.
Figure \ref{fig1: hReEPSL}(a) shows a contour plot of the real part
of the dielectric function, $\textrm{Re}\varepsilon_{L}(\boldsymbol{q},\omega)$,
as a function of frequency and momentum, with its zeros indicated
by white lines. The second zero, associated with the spin-demon mode,
is highlighted by solid circles. We recover the maximum momentum $q_{\mathrm{spl}}^{\mathrm{max}}\simeq0.349k_{F}$
reported in Ref. \citep{Agarwal2014}, obtained by restricting the
demon dispersion to the frequency window $\omega_{+,\downarrow}(q)<\omega<\omega_{-,\uparrow}(q)$.
Interestingly, when considering the broader pseudogap region, defined
by $\omega_{+,\downarrow}(q)<\omega<\omega_{+,\uparrow}(q)$, we identify
additional zeros of the real part of the dielectric function in two
distinct momentum ranges: a narrow window centered around $q\sim0.57k_{F}$
and a high-momentum region with $q>0.86k_{F}$. However, these additional
solutions are accompanied by substantial Landau damping, which significantly
reduces their lifetime and distinguishes them from the well-defined
spin-demon mode at intermediate momenta.

\begin{figure}
\begin{centering}
\includegraphics[width=0.5\textwidth]{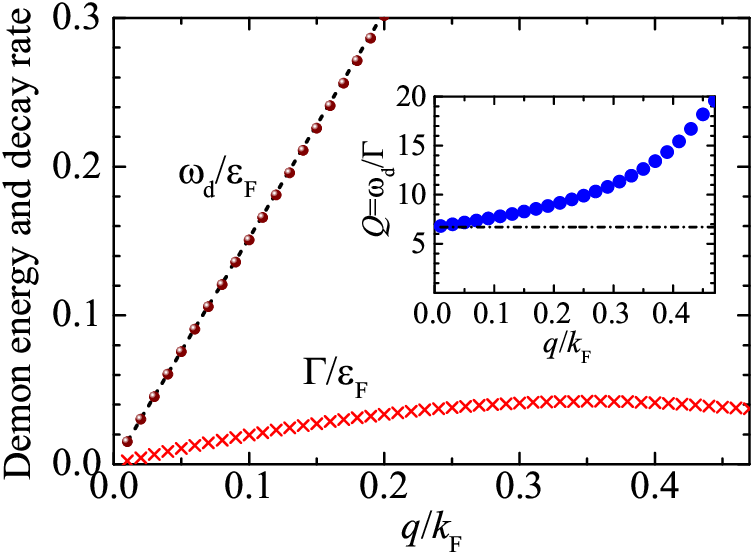} 
\par\end{centering}
\caption{\label{fig3: amDemonFreqs} Demon-mode dispersion at altermagnetic
coupling $\lambda=1$ without Zeeman field along the diagonal direction
($\varphi_{\boldsymbol{q}}=\pi/4$): The mode energy $\textrm{Re}\omega_{d}$
and decay rate $\Gamma=-\textrm{Im}\omega_{d}$ are represented by
solid circles and crosses, respectively. The dashed line shows the
analytic prediction derived in the main text, Eq. (\ref{eq:DemonEnergy}).
The inset displays the momentum dependence of the quality factor,
$Q=\omega_{d}/\Gamma$, which approaches the analytic small-momentum
prediction (dot-dashed line) in the long-wavelength limit, see, i.e.,
Eq. (\ref{eq:QaulityFactor}) with $r=(\lambda/2)\sin(2\varphi_{\boldsymbol{q}})=1/2$.}
\end{figure}

\begin{figure*}
\begin{centering}
\includegraphics[width=0.33\textwidth]{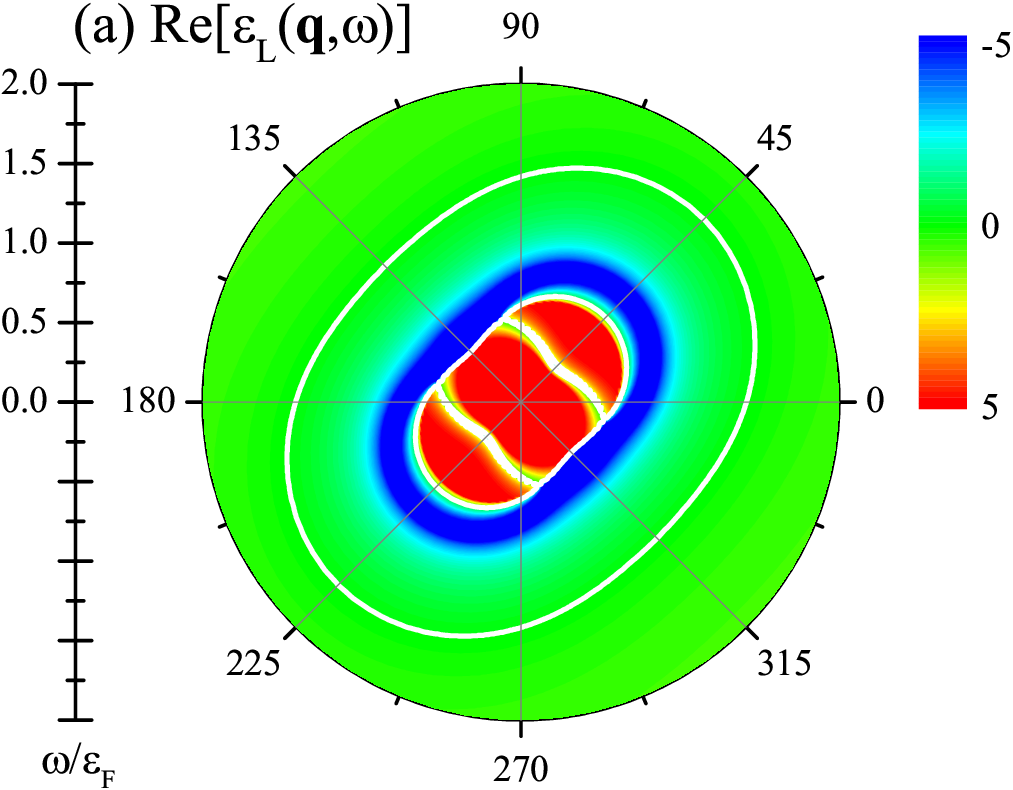}\includegraphics[width=0.33\textwidth]{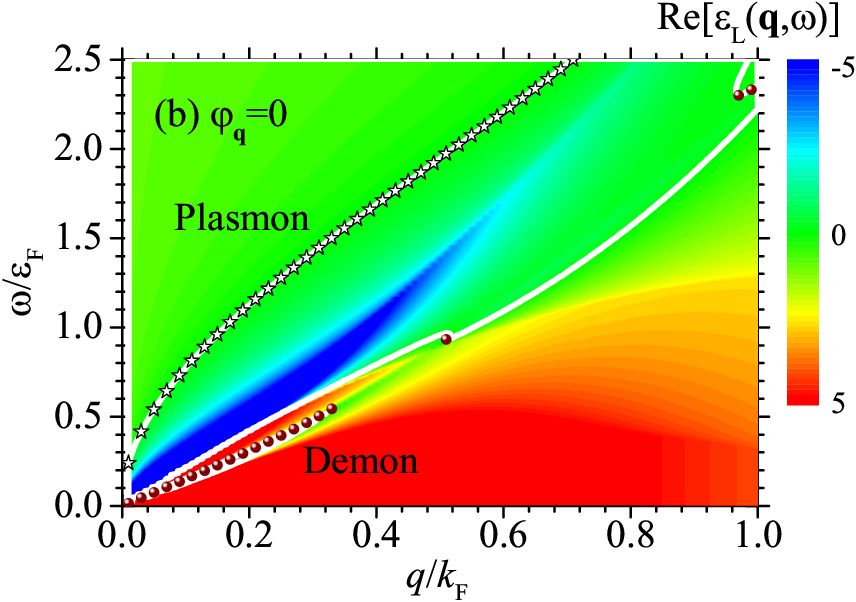}\includegraphics[width=0.33\textwidth]{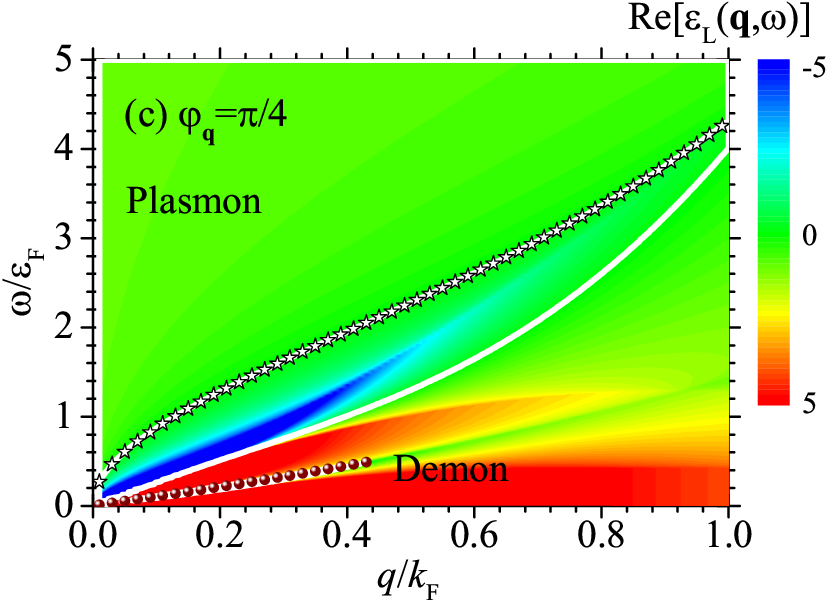} 
\par\end{centering}
\caption{\label{fig4: ReEPSL} (a) Polar contour plot of the real part of the
dielectric function, $\textrm{Re}\varepsilon_{L}(\mathbf{q},\omega)$,
in arbitrary units in the $\omega$-$\varphi_{\mathbf{q}}$ plane
for a spin-polarized altermagnetic metal with polarization $P=0.5$
and altermagnetic coupling $\lambda=1$, at a fixed momentum $q=0.3k_{F}$.
(b,c) Contour plots of $\textrm{Re}\varepsilon_{L}(\mathbf{q},\omega)$
in the $q$-$\omega$ plane for two momentum directions, $\varphi_{\mathbf{q}}=0$
in (b) and $\varphi_{\mathbf{q}}=\pi/4$ in (c). The demon mode (corresponding
to the second zero) and the plasmon mode are indicated by solid circles
and open stars, respectively. In all panels, the white curves mark
the zeros of $\textrm{Re}\varepsilon_{L}(\mathbf{q},\omega)$.}
\end{figure*}

\subsection{Altermagnetism-driven spin demons}

Beyond the Zeeman-field-induced case, spin demons can also emerge
in the absence of an external magnetic field, driven instead by altermagnetic
spin splitting. As pointed out by Gunnink et al. \citep{Gunnink2025},
this mechanism is strongly dependent on the direction of the transferred
momentum, $\varphi_{\boldsymbol{q}}$. To demonstrate this effect,
Fig. \ref{fig2: amReEPSL}(b) and \ref{fig2: amReEPSL}(c) show $\textrm{Re}\varepsilon_{L}(\boldsymbol{q},\omega)$
and $\textrm{Im}\varepsilon_{L}(\boldsymbol{q},\omega)$, respectively,
for an altermagnetic coupling $\lambda=1$ and zero spin polarization
$P=0$. We consider two representative momentum directions at the
fixed amplitude $q=0.3k_{F}$: along the $x$- (or $y$-) axis and
along the diagonal (or antidiagonal) direction. For the latter, with
$\phi_{\boldsymbol{q}}=\pi/4$, the imaginary part exhibits a characteristic
double shark-fin structure, similar to that found in the Zeeman-field-induced
case. Notably, the minimum between the two fins closely coincides
with the second zero of the real part of the dielectric function,
providing evidence for an altermagnetism-induced spin-demon mode.
This similarity demonstrates that altermagnetic spin splitting along
the diagonal and antidiagonal directions can play a role analogous
to Zeeman polarization in generating spin-demon excitations, as found
by Gunnink et al. \citep{Gunnink2025}.

To further elucidate the directional dependence of this phenomenon,
Fig. \ref{fig2: amReEPSL}(a) presents a polar contour plot of $\textrm{Re}\varepsilon_{L}(\boldsymbol{q},\omega)$,
with its zeros again indicated by white lines. The second zero, associated
with the spin-demon mode, is found predominantly along the four diagonal
and antidiagonal directions. As the momentum direction deviates from
$\phi_{\boldsymbol{q}}=\pm\pi/4$ and $\pm3\pi/4$, this additional
zero progressively disappears, indicating that the altermagnetic spin
demon is strongly anisotropic and can only be sustained within a restricted
range of momentum directions.

In Fig. \ref{fig3: amDemonFreqs}, we present the demon dispersion
as a function of the momentum magnitude $q=\left|\boldsymbol{q}\right|$
along the diagonal direction $\varphi_{\boldsymbol{q}}=\pi/4$. The
real part of the mode frequency $\omega_{d}$ and its imaginary part
(i.e., the decay rate $\Gamma$) are represented by solid circles
and crosses, respectively. The decay rate is obtained by expanding
the dielectric function to leading order around $\omega_{d}$, yielding
\begin{equation}
\Gamma=\left.\frac{\textrm{Im}\varepsilon\left(\boldsymbol{q},\omega\right)}{\partial_{\omega}\textrm{Re}\varepsilon\left(\boldsymbol{q},\omega\right)}\right|_{\omega=\omega_{d}}.\label{eq: DecayRate}
\end{equation}
We find that $\omega_{d}(q)$ exhibits a linear dependence on $q$,
confirming the acoustic nature of the demon mode. In contrast, the
decay rate $\Gamma$ deviates from linear behavior at larger momenta.
As a result, the quality factor $Q$ increases with increasing momentum,
as shown in the inset.

\subsection{Spin demons under both Zeeman field and altermagnetism}

We now turn to the more general situation in which the Zeeman field
and altermagnetism coexist. Figure \ref{fig4: ReEPSL}(a) presents
a polar contour plot of $\mathrm{Re}\epsilon_{L}(\boldsymbol{q},\omega)$
in the $\omega$-$\varphi_{\mathbf{q}}$ plane, for a fixed momentum
$q=0.3k_{F}$, polarization $P=0.5$, and altermagnetic coupling $\lambda=1$.
The zeros of $\mathrm{Re}\epsilon_{L}(\boldsymbol{q},\omega)$ exhibit
a pronounced angular dependence. The anisotropy of the outer zero,
which corresponds to the plasmon mode, can be understood from the
plasmon dispersion given in Eq. (\ref{eq: Plasmon2D}). More interestingly,
the inner zero, corresponding to the demon mode, displays a strong
directional dependence: it disappears when $\varphi_{\boldsymbol{q}}$
points along the antidiagonal direction, remains discernible near
$\varphi_{\boldsymbol{q}}\sim0$, and becomes particularly prominent
along the diagonal direction.

To clearly illustrate the demon modes in the latter two directions,
Fig. \ref{fig4: ReEPSL}(b) and Fig. \ref{fig4: ReEPSL}(c) show contour
plots of $\mathrm{Re}\epsilon_{L}(\boldsymbol{q},\omega)$ in the
$q$-$\omega$ plane for $\varphi_{\boldsymbol{q}}=0$ and $\varphi_{\boldsymbol{q}}=\pi/4$,
respectively. The demon modes are highlighted by solid circles. These
results clearly demonstrate the pronounced directional dependence
of the demon dispersion. In particular, the demon velocity is larger
along $\varphi_{\boldsymbol{q}}=0$ than along the diagonal direction
$\varphi_{\boldsymbol{q}}=\pi/4$.

At zero temperature, the spin-demon dispersion could be derived analytically
by taking the long-wavelength limit of the bare charge response function,
following the earlier work \citep{Agarwal2014,Gunnink2025}. To this
aim, we introduce the following dimensionless quantities, $\eta=(\lambda/2)\sin(2\varphi_{\boldsymbol{q}})$
and $a_{\sigma}=\sqrt{1+\sigma\eta}$. The characteristic squared
Fermi velocities projected along the momentum direction are 
\begin{equation}
V_{\pm}^{2}(\varphi_{q})=v_{F,\pm}^{2}a_{\pm}^{2}=\frac{2\mu}{m}(1\pm P)(1\pm\eta).
\end{equation}
Here, $V_{+}$ and $V_{-}$ correspond to the two spin species. For
convenience, we define $V_{1}=\min(V_{+},V_{-})$ and $V_{2}=\max(V_{+},V_{-})$,
so that $V_{1}\leq V_{2}$. In the long-wavelength limit, the spin-resolved
bare response functions then take the form 
\begin{equation}
\chi_{\sigma}^{0}(\boldsymbol{q},\omega)=N_{0}\left[\frac{u_{\sigma}}{\sqrt{u_{\sigma}^{2}-1}}-1\right],
\end{equation}
where $u_{\sigma}=(\omega+i0^{+})/(qV_{\sigma})$. The retarded square-root
prescription is understood throughout.

For the purely two-dimensional Coulomb interaction, $V_{c}(q)\propto1/q$,
the collective-mode condition $1-V_{c}(q)\textrm{Re}\chi_{cc}^{0}(\boldsymbol{q},\omega)=0$
reduces, to leading order in $q$, to 
\begin{equation}
\textrm{Re}\chi_{cc}^{0}(\boldsymbol{q},\omega)=\textrm{Re}\chi_{+}^{0}(\boldsymbol{q},\omega)+\textrm{Re}\chi_{-}^{0}(\boldsymbol{q},\omega)=0.
\end{equation}
A spin-demon mode can occur between the two particle-hole continua,
corresponding to $V_{1}<\omega_{d}/q<V_{2}$. In this regime, one
spin species has a real response, whereas the other has an imaginary
contribution due to decay into particle-hole excitations. The real
part of the collective-mode condition determines the leading mode
velocity. Specifically, taking $u_{1}=\omega/(qV_{1})>1$ and $u_{2}=\omega/(qV_{2})<1$,
we obtain $u_{1}/\sqrt{u_{1}^{2}-1}-2=0$. Its solution gives the
leading real part of the spin-demon dispersion, 
\begin{equation}
\omega_{d}(q)=\frac{2}{\sqrt{3}}V_{1}q.\label{eq:DemonEnergy}
\end{equation}
For this solution to lie between the two particle-hole continua, its
velocity must satisfy $2V_{1}/\sqrt{3}<V_{2}$. Thus, the condition
for the existence of a spin demon is $V_{2}/V_{1}>2/\sqrt{3}$. The
finite imaginary part of the response of the faster spin species gives
rise to Landau damping. Treating this contribution perturbatively
around the real solution (see Eq. (\ref{eq: DecayRate})), we obtain
the complex spin-demon energy 
\begin{equation}
\omega_{d}^{(C)}(q)\simeq\left[\frac{2}{\sqrt{3}}-i\frac{2}{9\sqrt{\left(V_{2}/V_{1}\right)^{2}-4/3}}\right]V_{1}q.
\end{equation}
Accordingly, the decay rate, defined by $\Gamma=-\textrm{Im}\omega_{d}^{(C)}$,
is 
\begin{equation}
\Gamma(q)=\frac{2V_{1}q}{9\sqrt{\left(V_{2}/V_{1}\right)^{2}-4/3}}.
\end{equation}
The quality factor is defined as the ratio of the demon energy to
its decay rate, 
\begin{equation}
Q=\frac{\omega_{d}}{\Gamma}=3\sqrt{3}\,\sqrt{\left(\frac{V_{2}}{V_{1}}\right)^{2}-\frac{4}{3}}.
\end{equation}
A larger separation between the two characteristic Fermi velocities
therefore produces a more weakly damped spin demon.

Finally, the condition for the existence of the mode can be expressed
directly in terms of the altermagnetic coupling, spin polarization,
and propagation direction. From the definitions of $V_{\pm}$, we
find 
\begin{equation}
\frac{V_{2}^{2}}{V_{1}^{2}}=\frac{1+r}{1-r},
\end{equation}
where $r=\left|P+\eta\right|/(1+P\eta)\geq0$. Consequently, the spin-demon
condition becomes $r>1/7$, or, equivalently, 
\begin{equation}
\frac{\left|P+\left(\lambda/2\right)\sin(2\varphi_{q})\right|}{1+\left(\lambda P/2\right)\sin(2\varphi_{q})}>\frac{1}{7}.
\end{equation}
The quality factor can likewise be written as 
\begin{equation}
Q=3\sqrt{\frac{7r-1}{1-r}}.\label{eq:QaulityFactor}
\end{equation}
These expressions show that the spin-demon mode is controlled by the
combined effect of spin polarization and altermagnetic spin splitting.
In particular, even in the absence of a Zeeman field, altermagnetism
can generate a spin demon for suitable propagation directions, as
discussed by Gunnink et al. \citep{Gunnink2025}. Conversely, the
mode can be suppressed along directions where the two effects compensate
each other. The quality factor increases with the separation of the
two particle-hole continua and becomes large as $r$ approaches unity.
The perturbative expression for the damping, however, is not reliable
arbitrarily close to the threshold $r=1/7$, where the mode approaches
the faster particle-hole continuum.

\begin{figure}
\begin{centering}
\includegraphics[width=0.5\textwidth]{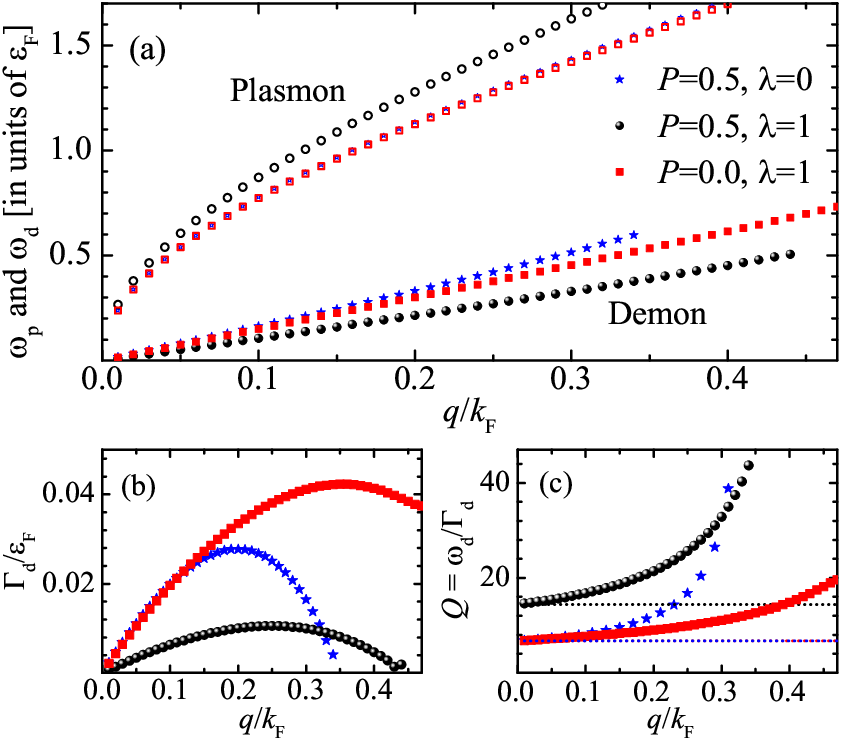} 
\par\end{centering}
\caption{\label{fig5: modFreqs} (a) Dispersion relations of the plasmon (open
symbols) and demon (solid symbols) modes for three parameter sets:
$P=0.5$ and $\lambda=0$ (stars), $P=0.5$ and $\lambda=1$ (circles),
$P=0$ and $\lambda=1$ (squares). (b,c) Corresponding demon-mode
decay rates $\Gamma$ and quality factors $Q=\omega_{d}/\Gamma$,
respectively. The dotted lines in (c) indicate the analytic predictions
for the quality factor in the long-wavelength (small-momentum) limit.
The momentum direction is along the diagonal direction $\varphi_{\mathbf{q}}=\pi/4$.}
\end{figure}

In Fig. \ref{fig5: modFreqs}, we present the demon-mode energy, decay
rate, and quality factor along the diagonal direction $\varphi_{\mathbf{q}}=\pi/4$,
for three different parameter sets of Zeeman field and altermagnetic
coupling, as indicated. From the analytic expressions, the two parameter
sets, $(P,\lambda)=(0.5,0.0)$ and $(0.0,1.0)$ would give rise to
identical mode velocities $V_{1}$ and share the same dimensionless
parameter $r=1/2$. Thus, their demon energies and decay rates would
coincide in the long-wavelength limit $q\rightarrow0$. In contrast,
for $(P,\lambda)=(0.5,1.0)$, the velocity $V_{1}$ could be reduced
by approximately a factor of $\sqrt{2}$, while $r$ increases to
$4/5$. 

The numerical results in Fig. \ref{fig5: modFreqs} confirm these
analytic expectations. As shown in Fig. \ref{fig5: modFreqs}(a),
the demon energies for the two parameter sets $(P,\lambda)=(0.5,0.0)$
and $(0.0,1.0)$ nearly coincide at small momenta and follow the linear
dispersion given by Eq. (\ref{eq:DemonEnergy}), $\omega_{d}\simeq(2/\sqrt{3})V_{1}q$.
The two branches begin to deviate noticeably for $q\gtrsim0.2k_{F}$.
In the Zeeman-field-induced case $(P,\lambda)=(0.5,0.0)$, the demon
branch terminates at approximately $q\simeq0.34k_{F}$, consistent
with the maximum momentum $q_{\mathrm{spl}}^{\mathrm{max}}\simeq0.349k_{F}$
discussed in Sec. III(A). By contrast, in the purely altermagnetic
case $(P,\lambda)=(0.0,1.0)$, it persists beyond $q=0.45k_{F}$.
When the Zeeman field and altermagnetism coexist, $(P,\lambda)=(0.5,1.0)$,
the demon energy is noticeably lower, due to the smaller velocity
$V_{1}$, while the branch extends up to $q\simeq0.44k_{F}$. On the
other hand, the plasmon dispersions of the two parameter sets $(0.5,0.0)$
and $(0.0,1.0)$ are identical, since the product $\lambda P$ vanishes
in both cases. In the presence of both the Zeeman field and altermagnetism,
the plasmon energy along the diagonal direction is enhanced by a factor
of $\sqrt{1+\lambda P/2}=\sqrt{5}/2\simeq1.12$ at long wavelengths,
following Eq. (\ref{eq: Plasmon2D}).

The decay rates shown in Fig. \ref{fig5: modFreqs}(b) reveal more
pronounced differences among the three cases. For all three parameter
sets, $\Gamma$ increases linearly with $q$ at small momenta, as
anticipated from the analytic expression for $\Gamma(q)$. With increasing
momentum, the decay rate reaches a maximum and then decreases. This
behavior is most notable for $(P,\lambda)=(0.5,0.0)$, where $\Gamma$
drops rapidly as the demon branch approaches its termination point.
Most notably, for the combined case $(P,\lambda)=(0.5,1.0)$, the
decay rate is approximately three times smaller than in the other
two cases over a broad momentum range. This leads to a remarkable
enhancement of the quality factor, as shown in Fig. \ref{fig5: modFreqs}(c).
In the long-wavelength limit, the numerical quality factors approach
the analytic predictions of Eq. (\ref{eq:QaulityFactor}), i.e., $Q=3\sqrt{5}\simeq6.7$
for $r=1/2$ and $Q=3\sqrt{23}\simeq14.4$ for $r=4/5$, as indicated
by the two dotted lines. At finite momenta, the quality factor increases
further with $q$. For the combined case, $Q$ exceeds $20$ already
at $q\simeq0.2k_{F}$ and reaches approximately $40$ at $q\simeq0.34k_{F}$.
By comparison, the quality factor of the purely altermagnetic spin
demon remains below $20$ up to $q\simeq0.45k_{F}$, whereas the rapid
increase in $Q$ for the Zeeman-field-induced spin demon is restricted
to a narrow momentum window close to the termination of its branch.
These results demonstrate that applying a moderate Zeeman field to
an altermagnetic metal can substantially enhance the spin-demon quality
factor, from around $10$ to several tens, along the diagonal direction
where the Zeeman and altermagnetic spin splittings add constructively.
Along the antidiagonal direction, where the two spin splittings instead
compete, the spin demon is instead suppressed, as already illustrated
in Fig. \ref{fig4: ReEPSL}(a).

\begin{figure}
\begin{centering}
\includegraphics[width=0.5\textwidth]{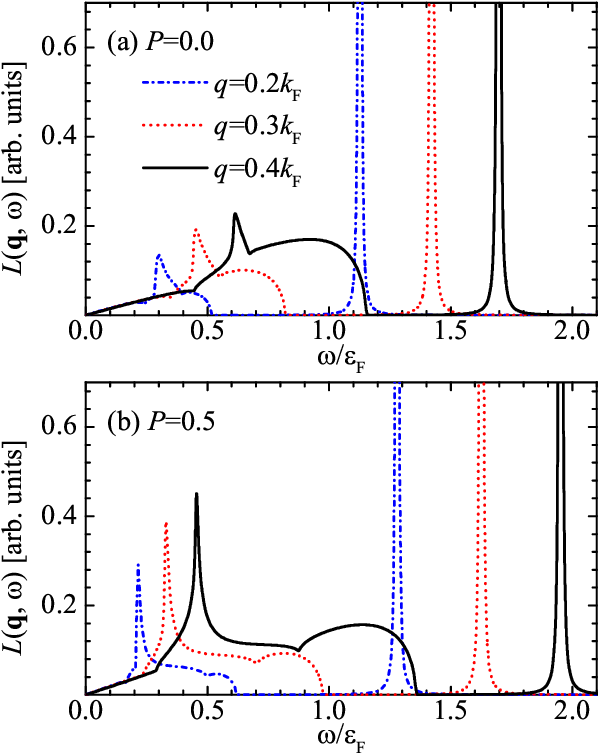}
\par\end{centering}
\caption{\label{fig6: ImRp} Electron energy-loss spectra $L(\mathbf{q},\omega)$
of an altermagnetic metal with altermagnetic coupling $\lambda=1$
for two spin-polarizations: $P=0$ (a) and $P=0.5$ (b). In each case,
the loss functions are shown for three representative momentum along
the diagonal direction ($\varphi_{\mathbf{q}}=\pi/4$): $q=0.2k_{F}$
(dot-dashed lines), $q=0.3k_{F}$ (dotted lines), and $q=0.4k_{F}$
(solid lines). A small broadening parameter of $0.0001\varepsilon_{F}$
is introduced for energies above the particle-hole continuum to clearly
resolve the plasmon mode.}
\end{figure}

To make a connection with experiments, in Fig. \ref{fig6: ImRp} we
report the EELS loss function $\mathcal{L}(\boldsymbol{q},\omega)$,
Eq. (\ref{eq:EELS_loss}), of an altermagnetic metal with $\lambda=1$
at three momenta along the diagonal direction, without {[}Fig. \ref{fig6: ImRp}(a){]}
and with {[}Fig. \ref{fig6: ImRp}(b){]} spin polarization. In both
cases, the loss function exhibits two distinct features: a sharp,
undamped plasmon peak at high energy, located above the particle-hole
continuum, and a low-energy demon peak, sitting on top of the broad
background of the particle-hole continuum. For $P=0$, the demon peak
appears at $\omega\simeq0.30\varepsilon_{F}$, $0.45\varepsilon_{F}$,
and $0.62\varepsilon_{F}$ for $q=0.2k_{F}$, $0.3k_{F}$, and $0.4k_{F}$,
respectively, in agreement with the demon dispersion shown in Fig.
\ref{fig5: modFreqs}(a). However, the demon peak is relatively weak
and asymmetric. It takes the form of a cusp-like structure, with a
height comparable to that of the continuum background. This is consistent
with the small quality factor, $Q\lesssim15$, found in Fig. \ref{fig5: modFreqs}(c)
for the purely altermagnetic spin demon.

Upon turning on the spin polarization to $P=0.5$, the demon peaks
shift to lower energies, $\omega\simeq0.22\varepsilon_{F}$, $0.33\varepsilon_{F}$,
and $0.46\varepsilon_{F}$, as a consequence of the reduced velocity
$V_{1}$. More importantly, the peaks become considerably sharper
and more pronounced, standing well above the continuum background
at all three momenta. As $q$ increases from $0.2k_{F}$ to $0.4k_{F}$,
the peak height increases and the peak becomes increasingly well separated
from the continuum background. This sharpening is a direct manifestation
of the enhanced quality factor, which increases from $Q\simeq22$
at $q=0.2k_{F}$ to $Q\simeq33$ at $q=0.3k_{F}$, and exceeds $40$
at larger momenta {[}see Fig. \ref{fig5: modFreqs}(c){]}. Indeed,
close to the demon energy, we may expand the dielectric function as
$\varepsilon(\boldsymbol{q},\omega)\simeq\partial_{\omega}\textrm{Re}\varepsilon(\boldsymbol{q},\omega_{d})(\omega-\omega_{d})+i\textrm{Im}\varepsilon(\boldsymbol{q},\omega_{d})$.
The loss function then takes a Lorentzian form, 
\begin{equation}
\mathcal{L}(\boldsymbol{q},\omega)\simeq\frac{1}{\partial_{\omega}\textrm{Re}\varepsilon(\boldsymbol{q},\omega_{d})}\frac{\Gamma}{\left(\omega-\omega_{d}\right)^{2}+\Gamma^{2}},\label{eq:LossLorentzian}
\end{equation}
whose width is set by the decay rate $\Gamma$ given in Eq. (\ref{eq: DecayRate}).
Thus, an enhanced quality factor directly translates into a narrower
and more prominent spectral peak, providing a clear spectroscopic
signature of long-lived spin demons. We also note that the plasmon
peaks shift upward by approximately $12$-$14\%$ upon introducing
spin polarization, consistent with the anisotropic enhancement factor
given in Eq. (\ref{eq: Plasmon2D}).

\section{Spin demons of a layered altermagnetic metal}

\begin{figure}
\begin{centering}
\includegraphics[width=0.5\textwidth]{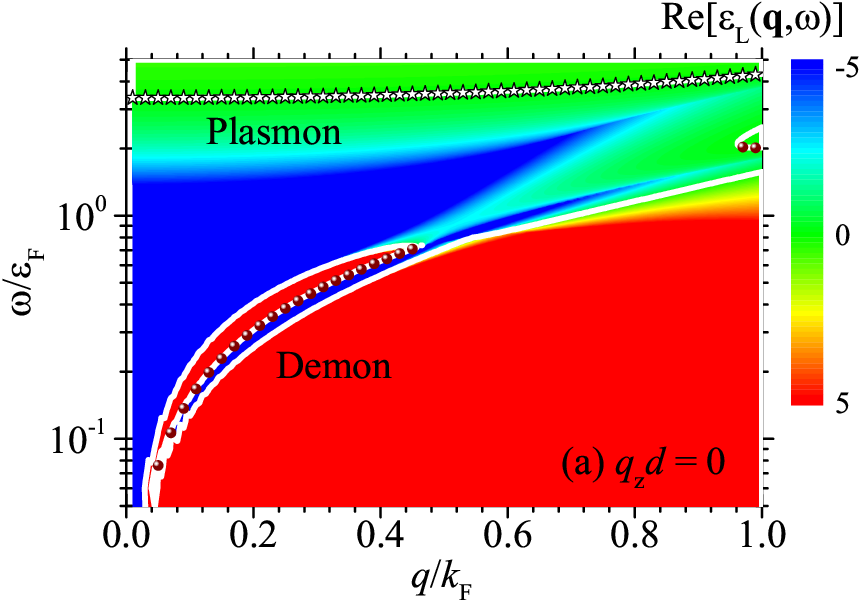} 
\par\end{centering}
\begin{centering}
\includegraphics[width=0.5\textwidth]{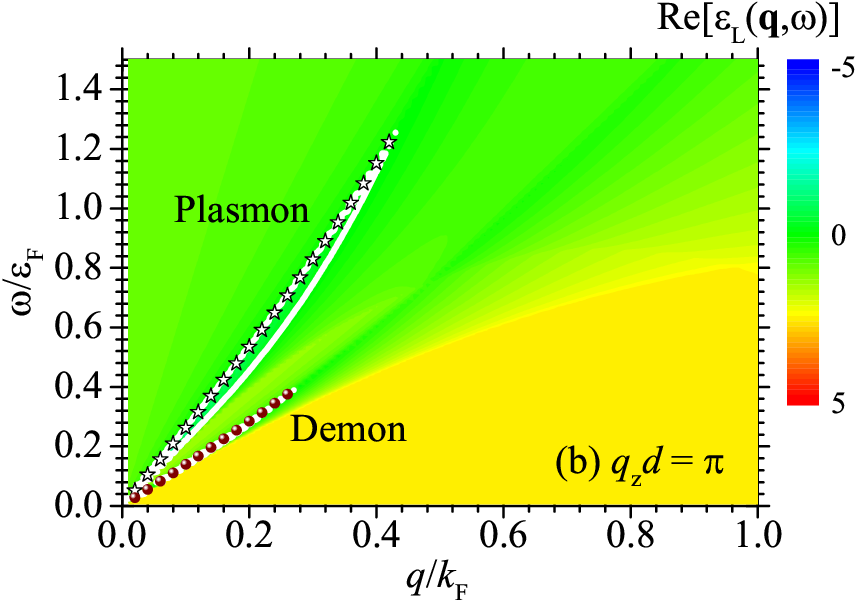} 
\par\end{centering}
\caption{\label{fig7: qzReEPSL} Contour plots of $\textrm{Re}\varepsilon_{L}(\mathbf{q},\omega)$
in the $q$-$\omega$ plane for an unpolarized layered altermagnetic
metal with altermagnetic coupling $\lambda=1$ along the diagonal
momentum direction ($\varphi_{\mathbf{q}}=\pi/4$). The out-of-plane
crystal momentum is set to $q_{z}=0$ in (a) and $q_{z}=\pi/d$ in
(b), where $d$ is the interlayer spacing. The demon mode, corresponding
to the second zero, and the plasmon mode are indicated by solid circles
and open stars, respectively. In both panels, the white curves mark
the zeros of $\textrm{Re}\varepsilon_{L}(\mathbf{q},\omega)$. Note
that the frequency axis in panel (a) is plotted on a logarithmic scale.}
\end{figure}

\begin{figure}
\begin{centering}
\includegraphics[width=0.5\textwidth]{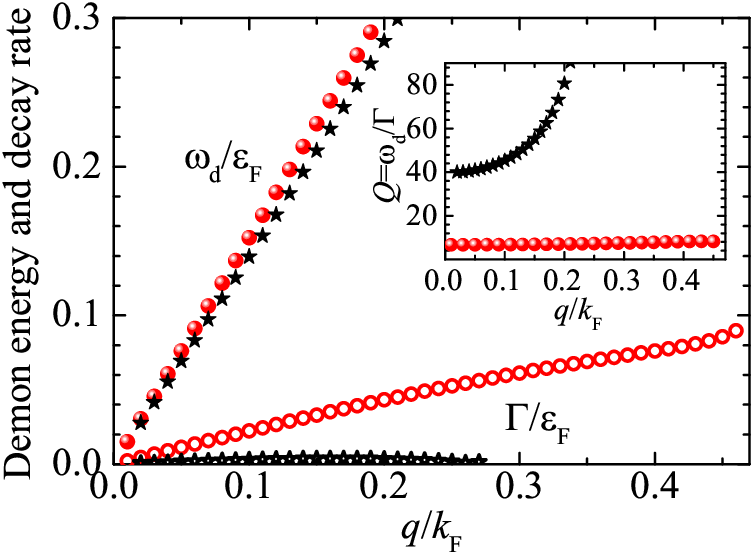} 
\par\end{centering}
\caption{\label{fig8: qzdepDemonFreqs} The demon-mode energy $\omega_{d}$
(solid symbols) and decay rate $\Gamma$ (open symbols) of an unpolarized
layered altermagnetic metal with altermagnetic coupling $\lambda=1$,
plotted as a function of the in-plane momentum along the diagonal
direction ($\varphi_{\mathbf{q}}=\pi/4$). The inset shows the corresponding
momentum dependence of the quality factor, $Q=\omega_{d}/\Gamma$.
Circles and stars represent the results for out-of-plane momenta $q_{z}=0$
and $q_{z}=\pi/d$, respectively.}
\end{figure}

We now extend our analysis to a layered altermagnetic metal, modeled
as an infinite stack of two-dimensional altermagnetic layers with
suppressed interlayer tunneling. Different layers are coupled only
through the long-range Coulomb interaction $V_{c}^{\mathrm{layer}}(q,q_{z})$
in Eq. (\ref{eq:V_layer}), as in the classic studies of semiconductor
superlattices and layered electron gases \citep{Fetter1974,DasSarma1982}.
In this geometry, the collective modes depend also on the out-of-plane
momentum $q_{z}$, which characterizes the relative phase of the density
oscillations in adjacent layers. We focus on the two limiting cases:
in-phase ($q_{z}=0$) and out-of-phase ($q_{z}=\pi/d$) oscillations
between adjacent layers. For concreteness, we consider an unpolarized
layered altermagnetic metal with $\lambda=1$, and take the in-plane
momentum along the diagonal direction $\varphi_{\boldsymbol{q}}=\pi/4$,
where the altermagnetic spin demon is most significant.

Figure \ref{fig7: qzReEPSL} shows contour plots of $\textrm{Re}\varepsilon_{L}(\boldsymbol{q},\omega)$
in the $q$-$\omega$ plane for $q_{z}=0$ {[}Fig. \ref{fig7: qzReEPSL}(a){]}
and $q_{z}=\pi/d$ {[}Fig. \ref{fig7: qzReEPSL}(b){]}. For in-phase
oscillations, the plasmon becomes an optical mode, with a finite energy
of approximately $3.3\varepsilon_{F}$ as $q\rightarrow0$, consistent
with the discussion in Sec. II(D). Note that a logarithmic frequency
scale is used in Fig. \ref{fig7: qzReEPSL}(a), in order to show both
the high-energy plasmon and the low-energy demon. In contrast, the
demon remains acoustic, with a dispersion nearly identical to that
of an isolated two-dimensional electron gas {[}compare with the squares
in Fig. \ref{fig5: modFreqs}(a){]}. Its branch survives up to $q\simeq0.45k_{F}$.
We also find an additional zero of $\textrm{Re}\varepsilon_{L}(\boldsymbol{q},\omega)$
near $q\sim k_{F}$ and $\omega\sim2\varepsilon_{F}$. As this zero
lies well inside the particle-hole continuum, we do not consider it
further. For out-of-phase oscillations, both the plasmon and the demon
become acoustic modes, as shown in Fig. \ref{fig7: qzReEPSL}(b).
The acoustic plasmon has a velocity comparable to the Fermi velocities
and lies just above the particle-hole continuum, entering it at $q\simeq0.43k_{F}$.
The demon is slightly softened compared with the case of $q_{z}=0$,
and its branch terminates at a smaller momentum, $q\simeq0.27k_{F}$.

The demon energy and decay rate obtained numerically are reported
in Fig. \ref{fig8: qzdepDemonFreqs}, together with the quality factor
in the inset. Although the demon energies at $q_{z}=0$ and $q_{z}=\pi/d$
are close to each other, their decay rates differ dramatically. For
$q_{z}=0$, the decay rate increases linearly with momentum, leaving
the quality factor nearly momentum-independent at $Q\simeq7$. For
$q_{z}=\pi/d$, in contrast, the decay rate is strongly suppressed
over the entire momentum range. As a result, the quality factor reaches
approximately $Q\simeq40$ in the long-wavelength limit, and increases
further to $Q\sim80$ at $q\simeq0.2k_{F}$. Thus, the out-of-phase
oscillations between adjacent layers yield an even more substantial
enhancement of the demon quality factor than that achieved through
the combined effects of the Zeeman field and altermagnetism discussed
in Sec. III(C).

These observations can be understood analytically by following the
same approach as in Sec. III(C), with $V_{c}(\boldsymbol{q})$ replaced
by its layered counterpart $V_{c}^{\mathrm{layer}}(q,q_{z})$ in Eq.
(\ref{eq:V_layer}). We first consider the case $q_{z}=0$. In the
long-wavelength limit, $V_{c}^{\mathrm{layer}}(q,0)\simeq e^{2}/(\epsilon_{0}\epsilon_{r}dq^{2})$
diverges even faster than the pure two-dimensional Coulomb interaction,
so that $1/V_{c}^{\mathrm{layer}}(q,0)\rightarrow0$. The collective-mode
condition $1-V_{c}^{\mathrm{layer}}\textrm{Re}\chi_{cc}^{0}=0$ thus
again reduces to $\textrm{Re}\chi_{cc}^{0}(\boldsymbol{q},\omega)=0$
at leading order, and all the results from Eq. (\ref{eq:DemonEnergy})
to Eq. (\ref{eq:QaulityFactor}) remain valid. For the parameters
considered in Fig. \ref{fig8: qzdepDemonFreqs}, we have $r=1/2$,
giving $Q=3\sqrt{5}\simeq6.7$, in good agreement with the numerical
result. For an isolated two-dimensional system, the next-order correction
to the collective-mode condition is governed by $1/V_{c}^{\mathrm{2D}}(q)\propto q$,
which partly explains the increase of $Q$ with momentum seen in Fig.
\ref{fig5: modFreqs}(c). In the layered system with $q_{z}=0$, however,
this correction instead scales as $1/V_{c}^{\mathrm{layer}}(q,0)\propto q^{2}$.
Its weaker momentum dependence explains why the quality factor remains
close to its long-wavelength value over a broader momentum range.

The situation is qualitatively different for $q_{z}=\pi/d$. As discussed
in Sec. II(D), the layered Coulomb interaction approaches a finite
constant as $q\rightarrow0$, $V_{c}^{\mathrm{layer}}(q,\pi/d)\simeq U\equiv e^{2}d/(4\epsilon_{0}\epsilon_{r})$.
It is therefore useful to introduce the dimensionless coupling 
\begin{equation}
g\equiv N_{0}U=\frac{d}{2Da_{B}^{*}},
\end{equation}
which characterizes the interlayer spacing in units of the effective
Bohr radius. As $1/U$ remains finite, the collective-mode condition
becomes $\textrm{Re}\chi_{+}^{0}(\boldsymbol{q},\omega)+\textrm{Re}\chi_{-}^{0}(\boldsymbol{q},\omega)=1/U$.
In the frequency window $V_{1}<\omega_{d}/q<V_{2}$, where $\textrm{Re}\chi_{2}^{0}=-N_{0}$
for the faster spin species, we obtain $u_{1}/\sqrt{u_{1}^{2}-1}=\kappa$,
with
\begin{equation}
\kappa\equiv2+\frac{1}{g}.\label{eq:kappa}
\end{equation}
Its solution gives the leading real part of the demon dispersion,
\begin{equation}
\omega_{d}(q)=\frac{\kappa}{\sqrt{\kappa^{2}-1}}V_{1}q.\label{eq:DemonEnergyLayer}
\end{equation}
In the limit $g\rightarrow\infty$, $\kappa\rightarrow2$ and we recover
Eq. (\ref{eq:DemonEnergy}). For any finite interlayer spacing, $\kappa>2$
and the demon velocity is reduced towards $V_{1}$, pushing the mode
closer to the particle-hole continuum edge of the slower spin species.
Requiring $u_{2}<1$ leads to the existence condition $V_{2}/V_{1}>\kappa/\sqrt{\kappa^{2}-1}$,
or equivalently, $r>1/(2\kappa^{2}-1)$. This condition is less restrictive
than the corresponding requirement $r>1/7$ found for the isolated
two-dimensional electron gas.

The decay rate can again be obtained from Eq. (\ref{eq: DecayRate}).
Using $\textrm{Im}\varepsilon=UN_{0}u_{2}/\sqrt{1-u_{2}^{2}}$ and
$\partial_{\omega}\textrm{Re}\varepsilon=UN_{0}(u_{1}^{2}-1)^{-3/2}/(qV_{1})$
at $\omega=\omega_{d}$, we find 
\begin{equation}
\Gamma(q)=\frac{\kappa V_{1}q}{\left(\kappa^{2}-1\right)^{3/2}\sqrt{\left(\kappa^{2}-1\right)\left(V_{2}/V_{1}\right)^{2}-\kappa^{2}}},
\end{equation}
and the quality factor 
\begin{equation}
Q=\left(\kappa^{2}-1\right)\sqrt{\frac{\left(2\kappa^{2}-1\right)r-1}{1-r}}.\label{eq:QaulityFactorLayer}
\end{equation}
Both expressions recover the results of Sec. III(C) when $\kappa=2$.
As $\kappa$ increases, the decay rate is suppressed through two complementary
mechanisms. First, the demon velocity moves away from the faster species,
reducing the available phase space for Landau damping, i.e., $u_{2}$
becomes smaller. Second, as $u_{1}$ approaches unity, the response
of the slower species becomes increasingly stiff, leading to a large
slope $\partial_{\omega}\textrm{Re}\varepsilon$ at the demon energy.
Physically, at $q_{z}=\pi/d$ the charge-density fluctuations in adjacent
layers oscillate out-of-phase and partially compensate each other's
long-range Coulomb field. Consequently, the spin demon no longer requires
complete cancellation of the in-plane charge-density fluctuation,
allowing a small residual charge component. This shifts the demon
closer to the particle-hole continuum edge of the slower species while
simultaneously suppressing Landau damping, thereby enhancing its lifetime.

\begin{figure}
\begin{centering}
\includegraphics[width=0.5\textwidth]{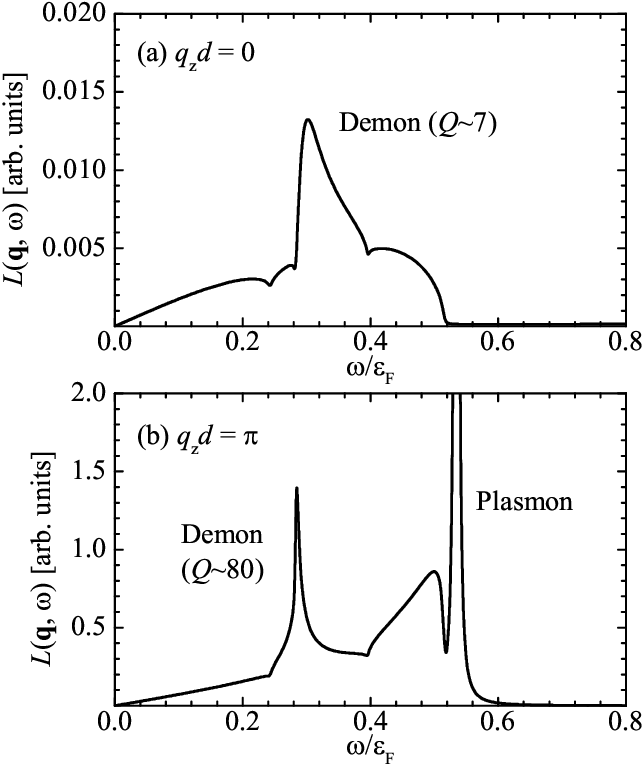}
\par\end{centering}
\caption{\label{fig9: qzdepImRp} Electron energy-loss spectra $L(\mathbf{q},\omega)$
of an unpolarized layered altermagnetic metal with altermagnetic coupling
$\lambda=1$ for two out-of-plane momenta, $q_{z}=0$ in (a) and $q_{z}=\pi/d$
in (b). Here, the in-plane momentum is fixed at $q=0.2k_{F}$ along
the diagonal direction ($\varphi_{\mathbf{q}}=\pi/4$). A small broadening
parameter of $0.0001\varepsilon_{F}$ is introduced for frequencies
above the particle-hole continuum to clearly resolve the plasmon mode.}
\end{figure}

\begin{figure}
\begin{centering}
\includegraphics[width=0.5\textwidth]{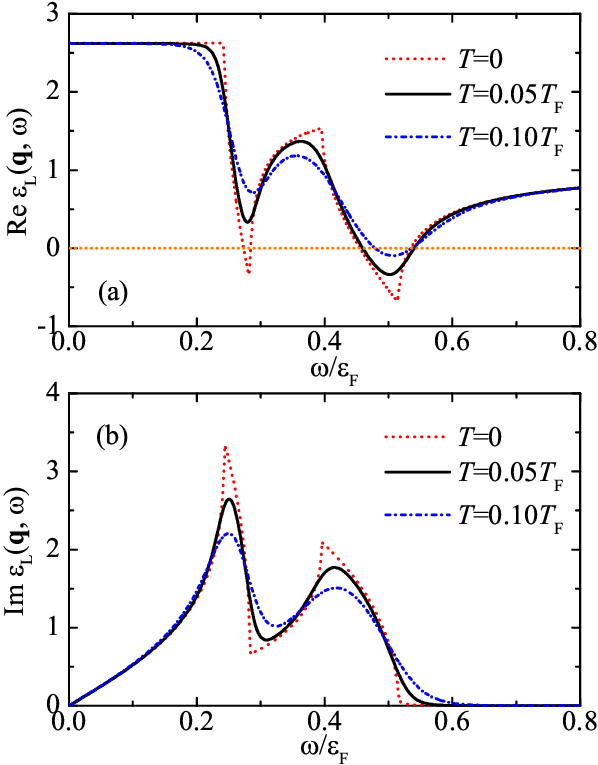}
\par\end{centering}
\caption{\label{fig10: tdepEPSL} Frequency dependence of the real (a) and
imaginary (b) parts of the dielectric function $\varepsilon_{L}(\mathbf{q},\omega)$
for an unpolarized layered altermagnetic metal with altermagnetic
coupling $\lambda=1$. The in-plane momentum is fixed at $q=0.2k_{F}$
along the diagonal direction ($\varphi_{\mathbf{q}}=\pi/4$), with
out-of-plane momentum set to $q_{z}=\pi/d$. Results are shown for
three temperatures: $T=0$ (dotted lines), $T=0.05T_{F}$ (solid lines)
and $T=0.1T_{F}$ (dot-dashed lines).}
\end{figure}

For the parameters considered in our calculations, the coupling constant
$g$ can be directly extracted from the static dielectric function,
$\textrm{Re}\varepsilon(\boldsymbol{q},\omega\rightarrow0)\simeq1+2g\simeq2.6$,
see Fig. \ref{fig10: tdepEPSL}(a) below, which gives $g\simeq0.8$
and $\kappa\simeq3.2$. Equation (\ref{eq:DemonEnergyLayer}) then
predicts a demon velocity of about $1.05V_{1}$, which is about $9\%$
smaller than the value $2V_{1}/\sqrt{3}\simeq1.15V_{1}$ at $q_{z}=0$.
This reduction is consistent with the slight softening of the demon
mode seen in Fig. \ref{fig8: qzdepDemonFreqs}. More strikingly, Eq.
(\ref{eq:QaulityFactorLayer}), evaluated at $r=1/2$, yields $Q=(\kappa^{2}-1)\sqrt{2\kappa^{2}-3}\simeq40$,
in excellent agreement with the long-wavelength limit of the numerical
quality factor shown in the inset of Fig. \ref{fig8: qzdepDemonFreqs}.
We note that, for very small interlayer spacing ($g\rightarrow0$),
the demon velocity approaches $V_{1}$ and our leading-order expansion
eventually breaks down, since finite-momentum corrections to the edge
of the slower particle-hole continuum become important. This is reflected
in the earlier termination of the demon branch at $q_{z}=\pi/d$ in
Fig. \ref{fig7: qzReEPSL}(b).

In Fig. \ref{fig9: qzdepImRp}, we present the corresponding EELS
loss function at $q=0.2k_{F}$. For in-phase oscillations {[}Fig.
\ref{fig9: qzdepImRp}(a){]}, the plasmon is an optical mode with
a relatively high energy of about $3.3\varepsilon_{F}$, and thus
lies outside the frequency window shown. The demon, characterized
with $Q\sim7$, manifests as a broad, asymmetric peak at $\omega\simeq0.30\varepsilon_{F}$
on top of the particle-hole continuum, resembling the purely altermagnetic
spin demon in Fig. \ref{fig6: ImRp}(a). Moreover, the overall magnitude
of the loss function is very small, since the strongly divergent Coulomb
interaction at $q_{z}=0$ makes $\left|\varepsilon(\boldsymbol{q},\omega)\right|$
large. In contrast, for out-of-phase oscillations {[}Fig. \ref{fig9: qzdepImRp}(b){]},
the loss function is enhanced by approximately two orders of magnitude.
The demon now emerges as a remarkably sharp peak at $\omega\simeq0.29\varepsilon_{F}$,
well separated from the continuum background, reflecting its substantially
larger quality factor of $Q\sim80$. The acoustic plasmon, located
just above the particle-hole continuum at $\omega\simeq0.54\varepsilon_{F}$,
appears as another sharp peak. These results demonstrate that out-of-phase
interlayer charge oscillations in layered altermagnetic metals provide
an effective means of realizing long-lived spin demons, which should
be readily distinguishable in momentum-resolved EELS measurements
with finite out-of-plane momentum transfer.

\section{Temperature effects}

\begin{figure}
\begin{centering}
\includegraphics[width=0.5\textwidth]{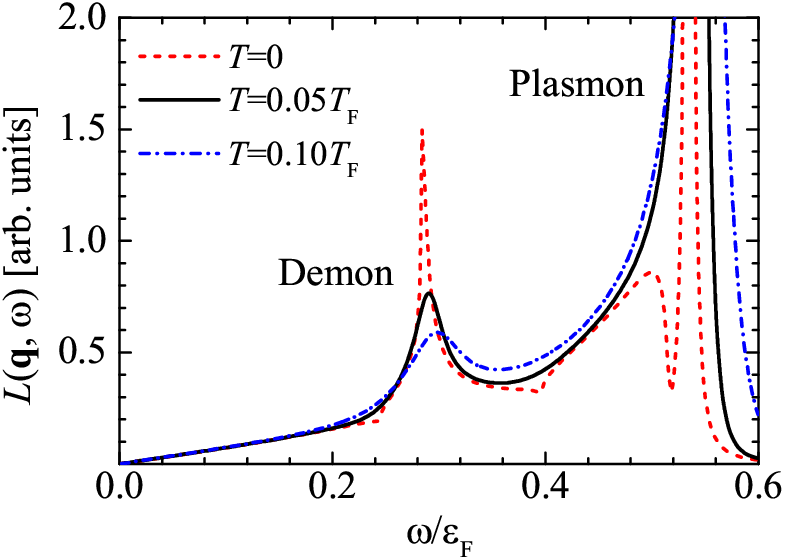} 
\par\end{centering}
\caption{\label{fig11: tdepImRp} Electron energy-loss spectra $L(\mathbf{q},\omega)$
of an unpolarized layered altermagnetic metal with altermagnetic coupling
$\lambda=1$, at the out-of-plane momentum $q_{z}=\pi/d$. The spectra
are shown for three temperatures: $T=0$ (dashed lines), $T=0.05T_{F}$
(solid lines) and $T=0.1T_{F}$ (dot-dashed lines). The in-plane momentum
is fixed at $q=0.2k_{F}$ along the diagonal direction ($\varphi_{\mathbf{q}}=\pi/4$). }
\end{figure}

We finally investigate the effect of finite temperature, which are
particularly important for assessing the experimental observability
of spin demons in real materials. At finite temperature, the bare
response functions are no longer given by the compact analytic form
of Eq. (\ref{eq:Lindhard2D}). We therefore evaluate Eq. (\ref{eq:bare_susceptibility})
numerically using the Fermi--Dirac distribution, and subsequently
calculate the dielectric function and the RPA charge response from
Eq. (\ref{eq:RPA_density}). Alternatively, the finite-temperature
bare response function could be obtained from its zero-temperature
counterpart through the Maldague identity \citep{Maldague1978,Giuliani2005}.
As the density of states of each spin species is constant in two dimensions,
the chemical potential at finite temperature is given by $\mu_{\sigma}(T)=k_{B}T\ln[e^{\mu_{\sigma}(0)/(k_{B}T)}-1]$,
which differs from its zero-temperature value only by an exponentially
small amount for $T\leq0.1T_{F}$, where $T_{F}=\varepsilon_{F}/k_{B}$
is the Fermi temperature. In what follows, we focus on the most favorable
configuration for observing spin demons, namely out-of-phase interlayer
oscillations with $q_{z}=\pi/d$, in an unpolarized layered altermagnetic
metal with $\lambda=1$. We take the in-plane momentum to be $q=0.2k_{F}$,
directed along the diagonal.

In Fig. \ref{fig10: tdepEPSL}, we plot the real and imaginary parts
of the dielectric function at three temperatures, $T=0$, $0.05T_{F}$,
and $0.1T_{F}$. At zero temperature, both $\textrm{Re}\varepsilon_{L}(\boldsymbol{q},\omega)$
and $\textrm{Im}\varepsilon_{L}(\boldsymbol{q},\omega)$ exhibit sharp
features at the edges of the spin-resolved particle-hole continua.
In particular, $\textrm{Re}\varepsilon_{L}(\boldsymbol{q},\omega)$
shows a narrow dip around $\omega\simeq0.28\varepsilon_{F}$, crossing
zero twice, where the second zero corresponds to the spin demon as
discussed before. At the same energy, $\textrm{Im}\varepsilon_{L}(\boldsymbol{q},\omega)$
exhibits a pronounced minimum between the two shark-fin-like structures,
indicating the strongly suppressed Landau damping of the demon mode.
As the temperature increases, the thermal smearing of the Fermi surfaces
progressively rounds off the sharp edges of the particle-hole continua.
Consequently, the dip in $\textrm{Re}\varepsilon_{L}(\boldsymbol{q},\omega)$
becomes shallower and no longer crosses zero at $T=0.05T_{F}$ and
$T=0.1T_{F}$. Meanwhile, the minimum in $\textrm{Im}\varepsilon_{L}(\boldsymbol{q},\omega)$
is gradually filled up by thermally activated particle-hole excitations.
Strictly speaking, the spin demon is therefore no longer associated
with a zero of $\textrm{Re}\varepsilon_{L}(\boldsymbol{q},\omega)$.
Nevertheless, it remains identifiable as a well-defined resonance
in the loss function, provided that $\left|\varepsilon_{L}(\boldsymbol{q},\omega)\right|$
remains sufficiently small. In contrast, the zero of $\textrm{Re}\varepsilon_{L}(\boldsymbol{q},\omega)$
associated with the acoustic plasmon at $\omega\simeq0.54\varepsilon_{F}$
persists at both finite temperatures, although the thermal tail of
$\textrm{Im}\varepsilon_{L}(\boldsymbol{q},\omega)$ now extends above
the zero-temperature upper edge of the particle-hole continuum.

The resulting EELS loss functions are presented in Fig. \ref{fig11: tdepImRp}.
As temperature increases, the demon peak progressively broadens and
its peak height decreases from approximately $1.5$ at $T=0$ to $0.77$
at $T=0.05T_{F}$ and $0.59$ at $T=0.1T_{F}$ (in arbitrary units).
Its peak position also exhibits a slight upward shift. The plasmon
peak is also broadened and shifted to higher energies, since it acquires
a finite damping from the thermally broadened particle-hole continuum.
Nevertheless, even at $T=0.05T_{F}$, the demon remains relatively
sharp and clearly distinguishable from the continuum background. This
thermal robustness can be qualitatively understood by comparing two
characteristic energy scales. The thermal smearing of the continuum
edge of the slower spin species is of the order of $[k_{B}T/(2\varepsilon_{F})]V_{1}q$,
arising from the thermal spread of the Fermi velocity, while the separation
between the demon energy and this edge is $(\kappa/\sqrt{\kappa^{2}-1}-1)V_{1}q\simeq0.05V_{1}q$
according to Eq. (\ref{eq:DemonEnergyLayer}). The two scales become
comparable at $T\sim0.1T_{F}$, consistent with the substantial broadening
of the demon peak observed at this temperature. Given that the Fermi
temperature of typical metallic systems is of the order of $10^{3}$
K or higher, our results suggest that long-lived spin demons could
survive up to rather high temperatures in layered altermagnetic metals.

\section{Conclusions and outlooks}

In summary, we have investigated spin demons in layered altermagnetic
metals with long-range Coulomb interactions, within the random-phase
approximation. By benchmarking against the previous results for spin
demons induced by either a Zeeman field \citep{Agarwal2014} or altermagnetic
order \citep{Gunnink2025}, we have established that their existence
and damping in the long-wavelength limit are governed by a single
dimensionless parameter, $r=\left|P+\eta\right|/(1+P\eta)$, which
characterizes the relative separation of the Fermi velocities of the
two spin species along the propagation direction. When the Zeeman
field and altermagnetism act together, the spin splittings add constructively
along the diagonal direction, and the demon quality factor is enhanced
from about $10$ to several tens. 

More importantly, we have demonstrated that in layered altermagnetic
metals with suppressed interlayer tunneling, out-of-phase charge-density
oscillations between adjacent layers ($q_{z}=\pi/d$) render the effective
Coulomb interaction finite at long wavelengths. This pushes the spin
demon towards the edge of the particle-hole continuum of the slower
spin species and strongly suppresses its Landau damping. The demon
quality factor then reaches about $40$ in the long-wavelength limit
and increases to $Q\sim80$ at finite momentum, even in the absence
of an external magnetic field. These long-lived spin demons give rise
to pronounced and narrow peaks in the EELS loss function, which remain
clearly distinguishable from the particle-hole continuum at temperatures
of a few percent of the Fermi temperature. Our findings identify quasi-two-dimensional
altermagnetic metals, such as KV$_{2}$Se$_{2}$O and RbV$_{2}$Te$_{2}$O
\citep{Jiang2025,Zhang2025}, as promising candidates for realizing
and detecting long-lived spin demons through momentum-resolved EELS
measurements \citep{Husain2023,Abbamonte2025}.

The present theory can be extended in several directions. Most importantly,
the RPA neglects exchange-correlation effects beyond the mean-field
level, which are known to be significant at the intermediate interaction
strength $r_{s}\sim2$ considered here \citep{Giuliani2005}. As the
spin demon is predominantly a spin-density excitation, it is expected
to be particularly sensitive to exchange effects, which are not captured
in the RPA spin channel. A natural improvement is therefore to include
spin-resolved local-field factors $G_{\sigma\sigma'}(\boldsymbol{q},\omega)$,
for instance, within the self-consistent scheme of Singwi, Tosi, Land,
and Sjölander \citep{Singwi1968,Giuliani2005}, or alternatively to
treat the short-range interactions within a Fermi-liquid framework
\citep{Rostami2025}. These corrections could shift the demon energy
and modify its damping, thereby refining the quantitative predictions
for its quality factor. Other important ingredients for a realistic
description include disorder scattering, which can be incorporated
through a Mermin-type relaxation-time approximation \citep{Mermin1970}
and gives an additional broadening of the demon peak, a finite interlayer
tunneling, the coupling to phonons \citep{Sinha1983}, and spin-orbit
coupling \citep{Sarwar2026}. Combining these effects with realistic
band structures for KV$_{2}$Se$_{2}$O and RbV$_{2}$Te$_{2}$O would
enable a quantitative prediction of the spin-demon spectra for future
EELS experiments.

\section{Statements and Declarations}

\subsubsection{Ethics approval and consent to participate }

Not Applicable.

\subsubsection{Consent for publication }

Not Applicable.

\subsubsection{Availability of data and materials }

The data generated during the current study are available from the
corresponding author upon reasonable request.

\subsubsection{Competing interests}

The authors have no competing interests to declare that are relevant
to the content of this article.

\subsubsection{Funding}

This research was supported by the Australian Research Council's (ARC)
Discovery Program, Grants Nos. DP240100248 (X.-J.L.) and DP240101590
(H.H.).

\subsubsection{Authors' contributions }

All the authors equally contributed to all aspects of the manuscript.
All the authors read and approved the final manuscript.

\subsubsection{Acknowledgements }

See funding support.

\subsubsection{Authors' information}

Hui Hu, Centre for Quantum Technology Theory, Swinburne University
of Technology, Melbourne 3122, Australia, Email: hhu@swin.edu.au

Xia-Ji Liu, Centre for Quantum Technology Theory, Swinburne University
of Technology, Melbourne 3122, Australia, Email: xiajiliu@swin.edu.au

\appendix

\begin{figure}
\begin{centering}
\includegraphics[width=0.5\textwidth]{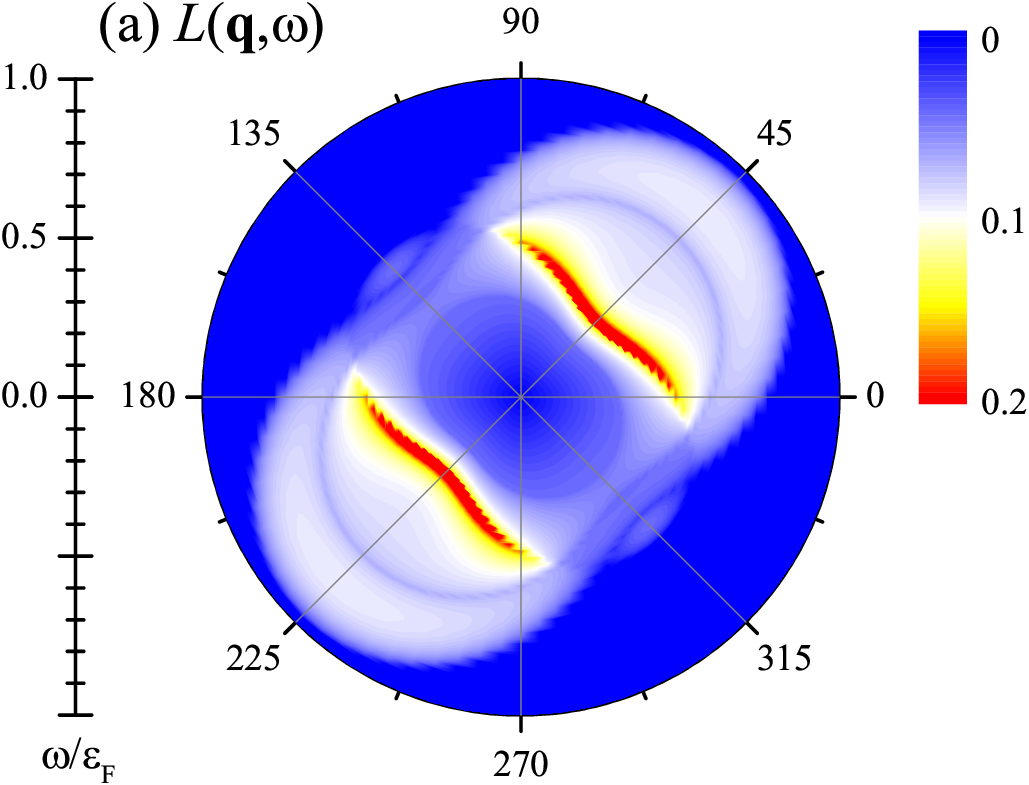} 
\par\end{centering}
\begin{centering}
\includegraphics[width=0.5\textwidth]{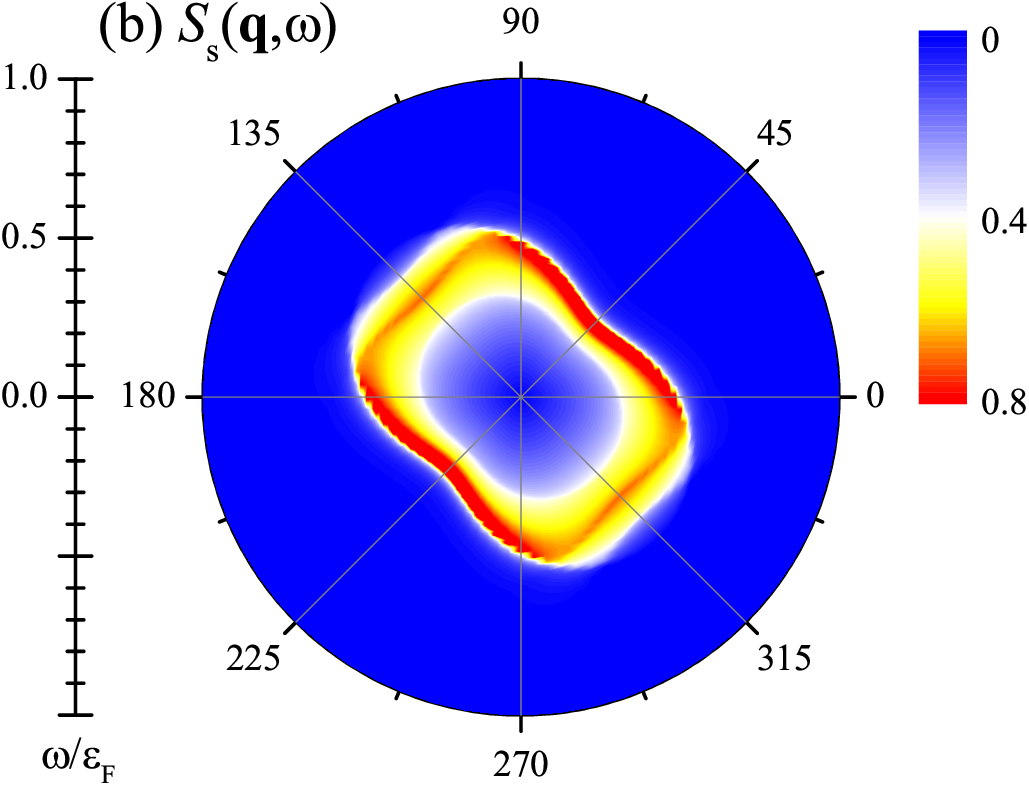} 
\par\end{centering}
\caption{\label{fig12: sDSFA2D} Polar contour plots of (a) the electron energy-loss
spectra $L(\mathbf{q},\omega)$ and (b) the spin-density dynamic structure
factor $S_{s}(\mathbf{q},\omega)$, in the $\omega$-$\varphi_{\mathbf{q}}$
plane for a spin-polarized altermagnetic metal with altermagnetic
coupling $\lambda=1$ and spin polarization $P=0.5$. The momentum
is fixed at $q=0.3k_{F}$.}
\end{figure}

\begin{figure}
\begin{centering}
\includegraphics[width=0.5\textwidth]{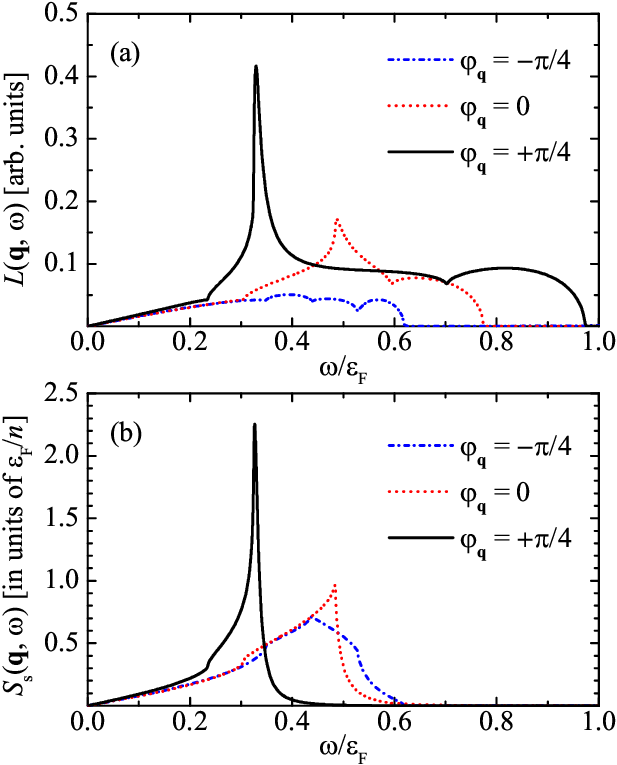} 
\par\end{centering}
\caption{\label{fig13: sDSFvaryA} Frequency dependence of (a) the electron
energy-loss spectra $L(\mathbf{q},\omega)$ and (b) the spin-density
dynamic structure factor $S_{s}(\mathbf{q},\omega)$, for a spin-polarized
altermagnetic metal with altermagnetic coupling $\lambda=1$ and spin
polarization $P=0.5$. Results are presented for three representative
momentum directions: $\varphi_{\mathbf{q}}=-\pi/4$ (dot-dashed lines),
$\varphi_{\mathbf{q}}=0$ (dotted lines), and $\varphi_{\mathbf{q}}=+\pi/4$
(solid lines), with momentum magnitude fixed at $q=0.3k_{F}$.}
\end{figure}

\section{EELS loss function and spin-density response function}

Here, we compare the EELS loss function with the spin-density response
function. In Ref. \citep{Gunnink2025}, spin-polarized EELS, which
probes the spin-density DSF $S_{s}(\boldsymbol{q},\omega)$ in Eq.
(\ref{eq:Sss}), was proposed to detect the spin demon. Here, we argue
that the conventional EELS loss function $\mathcal{L}(\boldsymbol{q},\omega)$
in Eq. (\ref{eq:EELS_loss}) provides a more suitable probe.

In Fig. \ref{fig12: sDSFA2D}, we compare polar contour plots of the
loss function and of the spin-density DSF in the $\omega$-$\varphi_{\boldsymbol{q}}$
plane, for a spin-polarized altermagnetic metal with $\lambda=1$
and $P=0.5$ at $q=0.3k_{F}$. The loss function {[}Fig. \ref{fig12: sDSFA2D}(a){]}
exhibits a pronounced, narrow ridge confined to a limited range of
momentum directions around the diagonals, $\varphi_{\boldsymbol{q}}=\pi/4$
and $5\pi/4$. This ridge follows precisely the angular dependence
of the demon mode identified from the zeros of $\textrm{Re}\varepsilon_{L}(\boldsymbol{q},\omega)$
in Fig. \ref{fig4: ReEPSL}(a), and fades away as the momentum direction
approaches the antidiagonal direction, where the spin demon ceases
to exist. Away from this ridge, the loss function contains only a
weak continuum background. By contrast, the spin-density DSF {[}Fig.
\ref{fig12: sDSFA2D}(b){]} exhibits a nearly closed ring of strong
spectral weight for \emph{all} momentum directions, including the
antidiagonal direction. Consequently, the anisotropic demon mode is
difficult to distinguish from the incoherent spin-fluctuation background
in the spin-density DSF.

This difference is further highlighted in Fig. \ref{fig13: sDSFvaryA},
where we plot the frequency dependence of both quantities for three
momentum directions. Along the diagonal, $\varphi_{\boldsymbol{q}}=+\pi/4$,
both the loss function and the spin-density DSF show a sharp peak
at the demon energy $\omega\simeq0.33\varepsilon_{F}$. Along $\varphi_{\boldsymbol{q}}=0$,
where a spin demon with $r=1/2$ and a modest quality factor exists,
both quantities show a cusp-like peak at $\omega\simeq0.49\varepsilon_{F}$.
However, along the antidiagonal direction, $\varphi_{\boldsymbol{q}}=-\pi/4$,
we have $P+\eta=0$ and hence $r=0$, i.e., the two spin species have
identical characteristic Fermi velocities, $V_{+}=V_{-}$, and no
spin demon exists. Consistent with this, the loss function exhibits
only a featureless continuum background. The spin-density DSF, however,
retains a broad peak with spectral weight comparable to that found
along $\varphi_{\boldsymbol{q}}=0$. A peak in the spin-density DSF
is therefore not an unambiguous signature of the spin demon.

The origin of this difference can be understood from the structure
of the RPA response functions. According to Eq. (\ref{eq:RPA_spin}),
the spin-density response can be decomposed as, $\chi_{ss}^{\mathrm{RPA}}=\chi_{ss}^{0}+V_{c}\chi_{sc}^{0}\chi_{cs}^{0}/\varepsilon$.
Only the second term contains the collective-mode pole associated
with a zero of the dielectric function, whereas the first term is
the bare spin response and is therefore not screened by the Coulomb
interaction. In two dimensions, the imaginary part of the bare response
of each spin species is strongly enhanced near the upper edge of its
particle-hole continuum, as can be seen from the factor $u_{\sigma}/\sqrt{1-u_{\sigma}^{2}}$
in the long-wavelength limit. Hence, the spin-density DSF always carries
large spectral weight from incoherent particle-hole excitations, irrespective
of whether a spin demon exists or not. By contrast, the loss function
$\mathcal{L}=\textrm{Im}\varepsilon/[(\textrm{Re}\varepsilon)^{2}+(\textrm{Im}\varepsilon)^{2}]$
is strongly suppressed inside the particle-hole continuum, where $\left|\varepsilon\right|$
is large, and develops a pronounced peak only when $\left|\varepsilon\right|$
becomes small, i.e., near a collective mode. Near the demon energy,
the loss function takes the Lorentzian form given in Eq. (\ref{eq:LossLorentzian}),
whose width directly measures the demon decay rate $\Gamma$. Thus,
the loss function selectively highlights collective excitations, including
the spin demon, which couples to the charge channel through its small
but finite charge component.

From an experimental perspective, the loss function is also more readily
accessible. It is directly measured by conventional EELS, including
momentum-resolved EELS with meV energy resolution, which has recently
been used to identify the Pines' demon in Sr$_{2}$RuO$_{4}$ \citep{Husain2023,Abbamonte2025}.
Spin-polarized EELS, on the other hand, requires a spin-polarized
electron source and/or spin-resolved detection, and has so far been
mainly used to study spin waves in ultrathin ferromagnetic films \citep{Vollmer2003}.
Extending this technique to probe low-energy longitudinal spin fluctuations
in altermagnetic metals would therefore be considerably more challenging.
For these reasons, we regard the conventional EELS loss function as
a more practical and suitable probe of spin demons in altermagnetic
metals than the spin-density DSF.

\end{document}